\documentclass{article}
\usepackage{jheppub}
\usepackage{graphicx}
\usepackage{amsmath,amssymb}
\usepackage{mathtools}
\usepackage{booktabs}
\usepackage{array}
\usepackage{cleveref}
\usepackage{orcidlink}

\graphicspath{{figures/}}
\newcommand{\LD}{\Lambda_{\rm d}}
\newcommand{\TRH}{T_{\rm RH}}
\newcommand{\TEW}{T_{\rm EW}}
\newcommand{\gag}{g_{a\gamma}}
\newcommand{\lah}{\lambda_{aH}}
\newcommand{\thd}{\theta_{\rm d}}
\newcommand{\Sloc}{S_{\rm loc}}
\newcommand{\dpi}{\pi}
\newcommand{\mpi}{m_\pi}
\newcommand{\fpi}{f_\pi}
\newcommand{\ent}{\mathfrak{s}}
\newcommand{\srcs}{\mathsf{s}}
\newcommand{\srcp}{\mathsf{p}}
\newcommand{\srcv}{\mathsf{v}}
\newcommand{\srca}{\mathsf{a}}
\newcommand{\srct}{\mathsf{t}}
\newcommand{\mechname}{exponential freeze-in}

\title{Exponential freeze-in of dark pions: a survey of portals to dark QCD}

\author[a,b]{Bea Noether\,\orcidlink{0000-0002-2947-3210}}\emailAdd{bea\_noether@berkeley.edu}
\affiliation[a]{Leinweber Institute for Theoretical Physics, University of California, Berkeley, CA 94720, USA}
\affiliation[b]{Ernest Orlando Lawrence Berkeley National Laboratory, Berkeley, CA 94720, USA}

\abstract{Dark matter can be produced by exponential growth. A feebly coupled particle that converts bath particles into copies of itself, $\chi\phi\to\chi\chi$, multiplies from a small seed, and its relic density is set by when the growth stops. The pions $\dpi$ of a confining dark sector realize this without new ingredients. A mediator $\phi$ to the Standard Model in thermal equilibrium provides the bath and a small seed, and the chiral Lagrangian of the dark pions generally contains the conversion vertex $\dpi\phi\to\dpi\dpi$. I survey the portals with one mediator coupled at lowest dimension, classified by the source of the chiral Lagrangian through which it couples. I judge each by the amplification $A$ of the relic density over ordinary freeze-in and its logarithmic slope $S$ in the reheat temperature $\TRH$. A good realization has $\ln A\gg1$ and $S\ll1$. Power counting shows that the two usually conflict. A conversion vertex with derivatives makes the growth fastest at the highest temperatures, so that $S\gtrsim\ln A$. Without a dark vacuum angle this holds for every spin-1 mediator. At large amplification it also holds for an axion-like particle (ALP) coupled to the dark gluons. Growth at temperatures of order the dark-pion mass, which forgets $\TRH$, needs a conversion amplitude proportional to the dark-quark mass. Pseudoscalars that couple through this mass have one. If the dark vacuum angle is nonzero, so do a CP-even scalar and a vector coupled to a dark flavor charge. Scans with a momentum-resolved Boltzmann solver, restricted to thermalized mediators allowed by current limits, confirm this. A pseudoscalar with a Yukawa coupling to the dark quarks, which is not a Goldstone boson, amplifies the relic density by up to seventeen e-folds with $S\leq0.1$. At such a sensitivity an ALP achieves far less, because periodicity ties its seed to its conversion coupling.}

\begin{document}
\maketitle

\section{Introduction}

In freeze-in \cite{hall_freeze-in_2010} the dark matter never reaches equilibrium with the Standard Model (SM) bath. It is produced by a feeble interaction from a negligible initial abundance, and its relic density measures the strength of that interaction. Bringmann et al.\ \cite{bringmann_dark_2021} and Hryczuk and Laletin \cite{hryczuk_dark_2021} pointed out that the same starting point allows a different history. If a dark-matter particle can convert a particle $\phi$ of the bath into a second dark-matter particle, a small abundance grows exponentially for as long as the conversion is faster than the expansion, and the relic density is set by when the growth stops. The required couplings lie between those of freeze-in and those of freeze-out. It is known as dark matter from exponential growth or pandemic dark matter \cite{bringmann_dark_2021} and, since the conversion is the inverse of semi-annihilation \cite{deramo_semi-annihilation_2010}, as semi-production \cite{hryczuk_dark_2021}. The same growth can produce sterile neutrinos \cite{Bringmann:2022aim}. I refer to it as \mechname{}, a name that states both its starting point, which is that of freeze-in, and what sets it apart from ordinary freeze-in. It extends the regimes of production through a portal, including those in which reactions within the dark sector matter \cite{Chu:2011be,Bernal:2015ova}, to a dark sector that grows while it stays far from equilibrium. Ref.~\cite{Bhatia:2026ultra} recently used exponential growth through a renormalizable conversion vertex to produce ultra-heavy dark matter from an assumed initial abundance.

The conversion changes the number of dark-matter particles by one, so they cannot be stabilized by a $\mathbb{Z}_2$ symmetry. The pions $\dpi$ of a confining dark sector \cite{hochberg_mechanism_2014,hochberg_model_2015} are stable by a dark flavor symmetry instead, and their chiral Lagrangian contains vertices with an odd number of dark pions. A mediator that couples to the dark quarks therefore comes with a conversion vertex $\dpi\phi\to\dpi\dpi$ whose form is dictated by the symmetries of the dark sector. It also comes with a seed, since whatever couples the mediator to three dark pions also couples it to pairs. Nothing has to be added for the purpose. Dark pions have been studied extensively for freeze-out through a mediator to the SM \cite{hochberg_model_2015,Lee:2015gsa,kamada_axionlike_2017,hochberg_strongly_2018,Kamada:2020wsf,davighi_topological_2026}, and for freeze-in without a growth phase, through gravity alone \cite{Garani:2021zrr} or through a complex scalar portal in a model of the strong CP problem \cite{Csaki:2025ikr}. Ref.~\cite{kamada_axionlike_2017} notes that semi-annihilation multiplies exponentially the dark pions produced from a bath of axion-like particles, in a regime in which the dark sector thermalizes. I am not aware of a study of the regime in which the growth stops before equilibrium and sets the relic density.

An exponential dependence of the relic density on the couplings is intrinsic to the mechanism. An exponential dependence on the history of the universe is not, and it separates a predictive realization from one that merely moves the tuning of freeze-in into the initial conditions. Whether it arises depends on whether seed and growth are dominated by low or by high temperatures \cite{elahi_ultraviolet_2015}. The question of this paper is therefore which portals to a confining dark sector realize \mechname{}, and how well. I take ``how well'' to have two parts. The first is how much of the relic density is due to the growth, and the second is how weakly it depends on the reheat temperature $\TRH$. I measure both by continuous quantities, the amplification $A$ and the sensitivity $S$ defined in \cref{sec:framework}.

\begin{figure}[t]
  \centering
  \includegraphics[width=\textwidth]{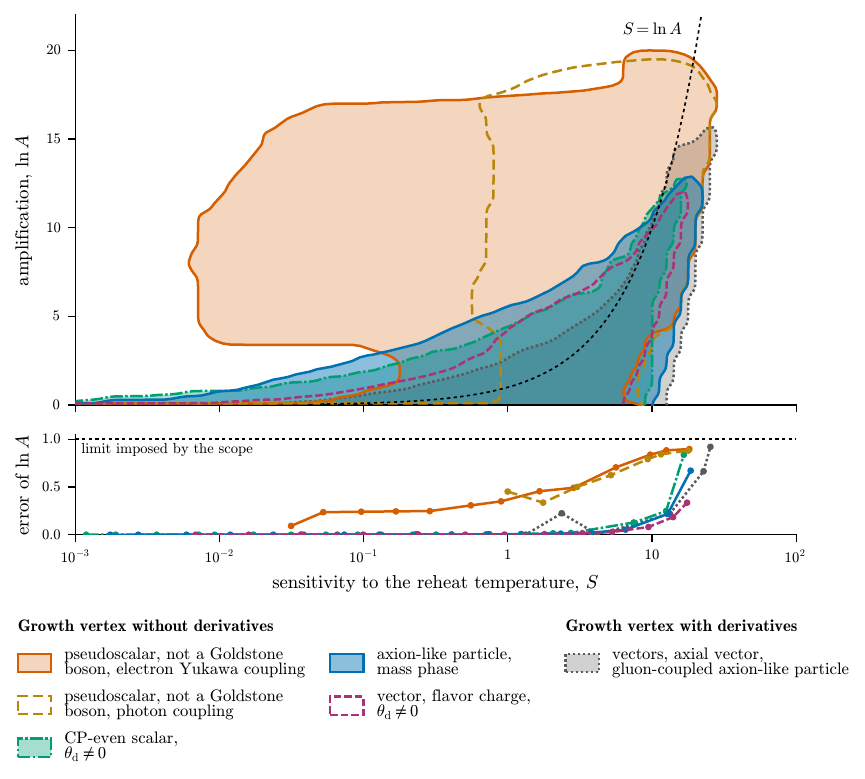}
  \caption{Amplification and sensitivity to the reheat temperature reached by the portals to dark QCD. Each region contains the relic solutions of one class of portal over all model points and reheat temperatures of the scans, restricted to solutions in the scope of \cref{sec:scope}. Solutions near the lower edge are ordinary freeze-in, and a portal realizes \mechname{} well to the extent that its region extends to the upper left. The legend separates the two classes of portal. The grey region collects the four portals whose growth vertex carries derivatives. It lies along and to the right of the dotted line $S=\ln A$, except at amplifications below about eight e-folds, where the gluon-coupled ALP reaches to its left. For the photon-coupled pseudoscalar and the vector with a dark vacuum angle only the outline is drawn. The pseudoscalar with only a Higgs-portal coupling is left out, and its largest values are given in \cref{tab:summary}. The outlines are smoothed over the spacing of the scans. The lower panel shows, with the same lines, the estimated error of $\ln A$ from the higher chiral orders (\cref{sec:scope}), and for the noncompact pseudoscalars also from the low-energy constants in their seed, for solutions on the upper edge of each region. The scope is defined such that it stays below one.}
  \label{fig:headline}
\end{figure}

The answer has a simple organizing principle, derived in \cref{sec:map}. Every coupling of a mediator to the dark quarks enters the low-energy theory through an external source of the chiral Lagrangian of the dark pions, and the dimension of the resulting growth vertex fixes the temperature dependence of the growth rate. If the vertex carries derivatives, the growth rate per Hubble time rises with temperature. The growth then acts only on the dark pions that exist at reheating, and the relic density depends on $\TRH$ as steeply as it is amplified, $S\gtrsim\ln A$. A growth amplitude that does not rise with energy must be proportional to the dark-quark mass, because only the explicit breaking of the dark chiral symmetry couples the dark pions, as Goldstone bosons, without derivatives. The mass can enter through the mediator, which is then a pseudoscalar or, when the dark sector has a vacuum angle, a CP-even scalar. It can also enter through the cubic self-coupling that the vacuum angle gives to the dark pions, and a vector coupled to a dark flavor charge then has such an amplitude as well. For all of these the growth happens at temperatures of order the dark-pion mass whenever the dark pions were seeded, and a large amplification is compatible with a relic density that has forgotten $\TRH$.

\Cref{fig:headline} summarizes what the scans of \cref{sec:spurion,sec:derivative} find. The portals with derivative growth are confined to the neighborhood of the line $S=\ln A$ and the region to its right. Among the portals whose growth amplitude is proportional to the dark-quark mass, which I call mass-spurion portals, a pseudoscalar with a linear coupling to the dark quarks occupies by far the largest region. It reaches about seventeen e-folds of amplification at sensitivities below a tenth. The scalar with a dark vacuum angle and the axion-like particle (ALP) follow with one to three e-folds at the same sensitivity, and the vector with a dark vacuum angle stays below one. The ALP is held back by periodicity, which ties its seed to its growth coupling. Growth then requires a small hierarchy between the dark confinement scale and the dark-pion mass, whereas insensitivity requires a large one.

\Cref{sec:framework} defines the mechanism, the two measures and the scope of the calculation. \Cref{sec:map} introduces the dark sector, classifies the portals and derives the power counting. \Cref{sec:spurion} treats the mass-spurion portals and \cref{sec:derivative} the portals with derivative growth, each with a figure of its parameter space and the limits on its mediator. \Cref{sec:comparison} compares the portals, \cref{sec:discussion} discusses the origin of the most favorable mediator and the prospects for discovery, and \cref{sec:conclusions} concludes. The numerical method and the limits on the mediators are summarized in \cref{app:numerics,app:limits}.

\section{Exponential freeze-in and its two measures}
\label{sec:framework}

\subsection{Seed and growth}
The dark matter consists of the pions $\dpi^a$ of a confining dark sector. A portal is a mediator $\phi$ with a coupling to the dark quarks and a coupling to the SM. I treat it as an effective theory in which the mediator mass and the couplings are inputs. A portal realizes the mechanism through two processes. The first is the growth $\dpi\phi\to\dpi\dpi$, in which a dark pion converts a mediator of the bath into a second dark pion. The second is a seed, a process that makes dark pions from bath particles alone. A seed always exists. The coupling of $\phi$ to three dark pions implies a coupling to pairs at second order, and the SM coupling of $\phi$ opens the production of dark pions through an off-shell mediator. The question is which seed dominates, and at which temperature.

A dark pion mostly meets the particles of the bath, since the dark pions themselves are dilute. If it meets nothing else, the Boltzmann equation is linear in the phase-space density of the dark pions. If their momenta are approximated as thermal at the temperature $T$ of the bath, it reduces to an equation for the yield $Y_\dpi=n_\dpi/\ent$, the number density in units of the entropy density $\ent$, as a function of $x=\mpi/T$,
\begin{align}
    \frac{dY_\dpi}{dx}=\mathcal{R}(x)+\gamma(x)\,Y_\dpi . \label{eq:generic}
\end{align}
Here $\mathcal{R}$ is the seed rate and $\gamma=n_\phi^{\rm eq}\langle\sigma v\rangle_{\dpi\phi\to\dpi\dpi}/(x\tilde H)$ is the growth rate per unit $x$, with $\tilde H=H/(1+\tfrac13 d\ln g_{*s}/d\ln T)$. Production starts from a negligible abundance at $x_0=\mpi/\TRH$, and
\begin{align}
    Y_\dpi(\infty)=\int_{x_0}^\infty dx\,\mathcal{R}(x)\,\exp\left[\int_x^\infty\gamma(x')\,dx'\right]. \label{eq:quadrature}
\end{align}
The inverse reaction $\dpi\dpi\to\dpi\phi$ and the annihilation of dark pions into bath particles are negligible. By detailed balance they are slower than the growth and the seed by the factors $n_\dpi/n_\dpi^{\rm eq}$ and $(n_\dpi/n_\dpi^{\rm eq})^2$. For the observed relic density $n_\dpi/n_\dpi^{\rm eq}$ is of order $10^{-6}$ or less at $T=\mpi$ and at most of order $10^{-3}$ at $T=\mpi/10$, where the growth has ended.

\Cref{eq:generic} is linear in the density because each dark pion meets only the bath. Two effects that it leaves out change the solutions. The first is that nothing keeps the dark pions at the temperature of the bath. In models of this kind the thermal approximation is known to misestimate the yield at fixed coupling by a factor of a few to more than an order of magnitude, although the coupling that gives the observed abundance shifts much less \cite{hryczuk_dark_2021,bhatia_closer_2025}. As long as the dark pions do not meet one another, linearity allows the generalization
\begin{align}
    Y_\dpi(\infty)=\int_{x_0}^\infty dx\int d^3p\;\mathcal{S}(x,p)\,w(x,p), \label{eq:linear}
\end{align}
where $\mathcal{S}$ is the spectrum of the seed and the response $w(x,p)$ is the number of dark pions at late times that descend from one dark pion of momentum $p$ present at $x$. I refer to \cref{eq:generic} as the number-density equation and to \cref{eq:linear} as the momentum-resolved one.

The second is that the dark pions react with one another. Elastic scattering is often faster than the expansion and gives them a common temperature $T'$ of their own. The reactions $2\dpi\leftrightarrow3\dpi$ and $2\dpi\leftrightarrow4\dpi$ change their number. With reactions the number density $n_\dpi$ obeys
\begin{align}
    \dot n_\dpi+3Hn_\dpi={}&\text{(seed and growth)}+\tfrac12 n_\dpi^2\,\langle\sigma v\rangle_{2\to3}(T')\left[1-\frac{n_\dpi}{n_\dpi^{\rm eq}(T')}\right]
    \nonumber\\&+n_\dpi^2\,\langle\sigma v\rangle_{2\to4}(T')\left[1-\left(\frac{n_\dpi}{n_\dpi^{\rm eq}(T')}\right)^2\right] , \label{eq:reactions}
\end{align}
while the energy density of the dark pions is changed by the seed, the growth and the expansion alone. The splitting of energetic dark pions turns kinetic energy into additional dark pions and cools them, until they are too cold to split, too dilute to meet, or in chemical equilibrium at $T'$. Its rate per volume is quadratic in the density of the dark pions, so each dark pion splits at a rate proportional to $n_\dpi$. The same is true of $\dpi\dpi\to\dpi\phi$, but that reaction is suppressed by the small coupling of the mediator. The splitting depends only on the interactions of the dark pions among themselves, and at small $\fpi/\mpi$ it can be faster than the expansion even when $n_\dpi$ is far below its equilibrium value. The inverse reaction $3\dpi\to2\dpi$ is slower than the splitting by the factor $n_\dpi/n_\dpi^{\rm eq}(T')$ and matters only close to chemical equilibrium. The leading amplitude of $2\dpi\to3\dpi$ is that of the five-pion term of the Wess--Zumino--Witten (WZW) action \cite{Witten:1983tw,hochberg_mechanism_2014}. In the notation of \cref{sec:map} it reads
\begin{equation}
  \mathcal L\supset\frac{N_c}{240\pi^2\fpi^5}\,\epsilon^{\mu\nu\rho\sigma}\langle\Pi\,\partial_\mu\Pi\,\partial_\nu\Pi\,\partial_\rho\Pi\,\partial_\sigma\Pi\rangle,\qquad\Pi=\dpi^a\lambda^a, \label{eq:wzw5}
\end{equation}
to which a dark vacuum angle adds tree diagrams of order $p^2$. The cross sections of $2\dpi\to3\dpi$ and $2\dpi\to4\dpi$ fall as $\fpi^{-10}$ and $\fpi^{-8}$, or as $\fpi^{-6}$ for the part of the former that the vacuum angle induces, so the reactions are important at small $\fpi/\mpi$ and negligible at large $\fpi/\mpi$. All results of this paper include them (\cref{sec:method}).

\subsection{Amplification and sensitivity}\label{sec:merit}
At fixed masses, the relic condition $\Omega_\dpi h^2=0.12$ \cite{Planck:2018vyg} fixes one coupling of the dark sector, which I take to be the growth coupling. All quantities are evaluated on that solution. The amplification
\begin{align}
    A\equiv\frac{Y_\dpi(\infty)}{Y_\dpi(\infty)\big|_{\rm seed}}
\end{align}
is the relic density in units of that from the seed alone, at the same couplings and the same reheat temperature. Ordinary freeze-in has $A=1$, and $\ln A$ counts the e-folds by which the seeded dark pions have multiplied. Most of them are due to the growth. The splitting among the dark pions is included and adds one or two at small $\fpi/\mpi$.

The dependence on the history enters through $\TRH$, which I treat as an axis of every model point. The relic condition is imposed at each value of $\TRH$, and the couplings are then held fixed while the reheat temperature is varied. The slope and the sensitivity are
\begin{align}
    \Sloc(\TRH)\equiv\frac{d\ln\Omega}{d\ln\TRH},\qquad
    S\equiv\ln\frac{\Omega(\TRH)}{\Omega(\TRH/e)} . \label{eq:S}
\end{align}
The sensitivity is the average of the slope over the e-fold of reheat temperature just below the one at which the relic condition is imposed. Without reactions among the dark pions both are non-negative, since at fixed couplings an earlier start can only add dark pions. With them, an earlier start can also cool the dark pions and slow down a growth that rises with energy. For the vectors $S$ then turns slightly negative on a permille of the solutions, down to $-0.25$, and bounds on $S$ in this paper refer to its magnitude. A value $S=0.1$ means that the relic density changes by ten percent when the reheat temperature is lowered by a factor $e$. A value $S=1$ means that it is proportional to $\TRH$ there.

Both are measures of degree, and neither has a natural critical value. I therefore do not sort solutions into those that are ``explosive'' and those that are not. I compare portals by the region of the plane of $S$ and $\ln A$ that their solutions occupy, as in \cref{fig:headline}, and I quote the largest amplification found at $S\leq0.1$ and at $S\leq1$.

\subsection{Scope}\label{sec:scope}
Three restrictions define the solutions that enter the results. Each is a choice of scope and not a requirement of the mechanism, and I state where relaxing it would change a number.

The first concerns the mediator. The growth needs a population of mediators, and I take them to form a thermal bath in equilibrium with the SM while the dark matter is produced, and to decay afterwards. A decoupled mediator population or a dark bath at its own temperature could support the same growth, but the thermal case has a practical merit. The coupling that keeps the mediator in equilibrium also fixes its decays and its production in the laboratory, so the history can be tested through the mediator. The calculation assumes the thermal bath at every temperature between $\TRH$ and the end of the growth. I therefore keep a solution only if the SM coupling of its mediator gives a thermalization rate above the Hubble rate at every temperature between $\mpi$ and $\TRH$, and if the mass and coupling of the mediator are allowed by the laboratory, astrophysical and cosmological limits of \cref{app:limits}. The condition at high temperature matters, because a mediator that thermalizes through a renormalizable coupling has a rate per Hubble time that falls with temperature. The rates are those of leading order described in \cref{app:numerics}. The SM coupling is thus bounded from below by thermalization up to $\TRH$ and from above by the seed that it opens.

The second concerns the reheat temperature. It is a free parameter of the history, and I consider $\mpi\leq\TRH\lesssim2\times10^3\,\mpi$. The dark sector never has a bath of its own, so its vacuum is confined whatever the temperature of the SM. What limits the description by dark pions is the energy of the collisions that produce and convert them. Let $\LD$ be the scale at which the dark chiral expansion breaks down. The amplitudes are of leading chiral order, and the corrections to them are of relative order $s/\LD^2$ with coefficients that are not known for a general dark sector. I estimate the resulting error by multiplying the leading-order amplitudes of the growth, of the seed and of the reactions among the dark pions by $(1+s/\LD^2)^{\pm1}$, independently of one another and at fixed relic density. The upward factor is held constant above $\LD$. The largest shifts of $\ln A$ in the two directions define its error. The error has both signs because $\ln A$ depends mainly on the strength of the growth relative to the seed, and either of the two can receive the larger correction. I require that the error stays below one e-fold, so that $A$ is known to within a factor of $e$. This limits the reheat temperature to $\LD/10$ for the CP-even scalar, $\LD/14$ for the mass-phase ALP and $\LD/16$, $\LD/20$, $\LD/28$ and $\LD/36$ for the vector coupled to a dark flavor charge, the axial vector, the vector coupled to dark baryon number and the gluon-coupled ALP (\cref{sec:map}). For the noncompact pseudoscalar $\LD$ is not tied to the couplings. I take it to be $15\,\TRH$, or $10^2\,\mpi$ where that is larger, for reasons given in \cref{sec:pyk}. This is sufficient for the largest amplifications with each of its SM couplings. The low-energy constants that fix its seed are a second source of error, which the errors quoted for this portal include. The limit is stricter for growth vertices with derivatives, whose rate is dominated by the hardest collisions. The estimate assumes coefficients of order one and is not a strict bound. These limits are the boundary of the scope, and no solution beyond them is used anywhere in this paper. The errors are quoted in \cref{tab:summary} and drawn in \cref{fig:headline}, and their calculation is described in \cref{app:numerics}. The electroweak crossover is not a boundary of the calculation. An operator that couples the mediator to the SM is matched across it onto the gauge-invariant operator of lowest dimension, with the temperature dependence of the Higgs expectation value taken from the lattice \cite{DOnofrio:2015gop}, and the change of the seed at the crossover is part of the slope.

The third concerns the dark matter, which I take to consist of dark pions only. The lightest dark baryons are stable and are pair-produced by the mediator bath with a suppression $e^{-2M_B/\TRH}$. A relic density shared between dark pions and dark baryons is possible. With $M_B\simeq1.4\,\LD$, as for the baryons of QCD, the limits on $\TRH$ make the suppression factor smaller than $e^{-28}$. For the ALP portal, whose scans record the dark-baryon density, the dark baryons then make up a fraction below $10^{-12}$ of the dark matter.

The dark pions must also satisfy the limit on their elastic scattering from galaxy clusters \cite{Randall:2008ppe,Tulin:2017ara}, which I take as $\sigma/\mpi<1~{\rm cm}^2/{\rm g}$ (\cref{app:limits}). Their reactions with one another are part of the equations and restrict nothing.

These choices define what the sensitivity measures. $S$ describes the dependence on $\TRH$ for production from a vanishing abundance at instantaneous reheating. Dark pions, dark quarks or dark gluons present at reheating are multiplied by the same factor $e^{E}$ as the earliest seeded dark pions, with $E$ at least of the order of $\ln A$. For $\ln A\simeq17$ the primordial yield must then be below $Y_{\rm obs}e^{-17}\sim2\times10^{-17}\,({\rm GeV}/\mpi)$. For an inflaton of mass $10^{13}$~GeV that reheats to $100$~GeV this requires a branching ratio into the dark sector below a few times $10^{-6}\,({\rm GeV}/\mpi)$ if each decay leaves one dark pion. A decay to dark quarks or gluons produces a jet of many, and the bound is tighter by their multiplicity. A large amplification thus moves the exponential sensitivity of freeze-in to the dark-sector content of the inflaton decay products, for every portal, and $S$ does not measure that. A reheating that is not instantaneous, with a maximal temperature above $\TRH$ \cite{Garcia:2017tuj}, is harmless for the portals whose production happens at $T\sim\mpi$, and makes matters worse for the derivative portals.

\subsection{Method}\label{sec:method}
All portals are solved with one code, described in \cref{app:numerics}. A model point is a set of masses and couplings of the portal. On a grid of reheat temperatures the growth coupling is fixed by the relic condition, and $A$, $S$ and $\Sloc$ are recorded together with $\TRH/\LD$, the thermalization rate of the mediator and its status with respect to the limits. No solution is removed because of its value of $A$ or $S$.

The linear \cref{eq:linear} is solved first, at every point, and the full equations with the reactions among the dark pions are then solved in momentum space, starting from its relic coupling, at the points that lie in scope. The noncompact pseudoscalar of \cref{sec:pyk} does not need the second step, because $\LD$ is at least $10^2\,\mpi$ there and the reactions change $\ln A$ by less than $0.1$. An independent Monte Carlo simulation without reactions among the dark pions agrees with the solution of the linear equation within a few percent in the yield. With the reactions switched off, the solver of the full equations reproduces that solution (\cref{app:numerics}).

\section{Dark QCD and the map of portals}
\label{sec:map}

\subsection{The dark sector}
The dark sector is an $SU(N_c)$ gauge theory with $N_f$ flavors of dark quarks $q$ of a common mass $m_q$, confining at a scale $\LD$. Its $N_f^2-1$ dark pions $\dpi^a$ have mass $\mpi$ and decay constant $\fpi$, in the normalization in which the pion decay constant of QCD is $92$~MeV. They are stable by the unbroken $SU(N_f)$ dark flavor symmetry and constitute the dark matter. Throughout, the symbols $q$, $m_q$, $\dpi$, $\mpi$, $\fpi$, $N_c$, $N_f$, the dark-gluon field strength $G$, the vacuum angle $\thd$ and the low-energy constants refer to the dark sector. Particles of the SM are named explicitly, and quantities of QCD are labeled as such. I take $\LD\simeq4\pi\fpi/\sqrt{N_f}$ and, in the scans, $N_c=3$, which enters the WZW vertices, the low-energy constant $L_7$ through the $\eta'$ and the dark-baryon mass. The leading-order Lagrangian in the presence of external sources is \cite{gasser_chiral_1985}
\begin{equation}
  \mathcal L_2=\frac{\fpi^2}{4}\langle D_\mu U D^\mu U^\dagger\rangle+\frac{\fpi^2}{4}\langle \mathcal{X} U^\dagger+U\mathcal{X}^\dagger\rangle,
  \qquad U=e^{i\dpi^a\lambda^a/\fpi}, \label{eq:L2}
\end{equation}
where $\langle\cdot\rangle$ is the trace over dark flavors and $\langle\lambda^a\lambda^b\rangle=2\delta^{ab}$. The sources are matrices in dark-flavor space that couple to the dark-quark bilinears in the underlying theory,
\begin{equation}
  \mathcal L_{\rm quark}\supset\bar q\,\gamma^\mu(\srcv_\mu+\gamma_5\srca_\mu)\,q-\bar q\,(\srcs-i\gamma_5\srcp)\,q+\bar q\,\sigma^{\mu\nu}\srct_{\mu\nu}\,q .
\end{equation}
The vector and axial sources enter \cref{eq:L2} through the covariant derivative $D_\mu U=\partial_\mu U-i(\srcv_\mu+\srca_\mu)U+iU(\srcv_\mu-\srca_\mu)$. The scalar and pseudoscalar sources enter through $\mathcal{X}=2B(\srcs+i\srcp)$, where $B$ is proportional to the dark-quark condensate. Without a mediator $\srcs=m_q$ and $\mpi^2=2Bm_q$. The tensor source appears first at the next order \cite{Cata:2007ns}. The sector of odd intrinsic parity is described by the Wess--Zumino--Witten (WZW) term \cite{Wess:1971yu,Witten:1983tw}.

Degenerate dark quarks are a simplifying choice, and it is useful to say at the outset what changes without it. The dark flavor symmetry is reduced to $U(1)^{N_f-1}$. The dark pions that carry these charges remain stable, and their masses split at first order in the differences of the dark-quark masses. The neutral dark pions are no longer protected. A mediator that couples to a flavor-singlet density of the dark quarks mixes with them, since the term of \cref{eq:L2} that is linear in both is proportional to $\langle M\lambda^a\rangle$ with $M$ the dark-quark mass matrix. This is the analog of the mixing of the QCD axion with the neutral pion of QCD. The neutral dark pions then inherit the decays of the mediator to the SM and drop out of the dark matter. The classification below does not depend on the degeneracy, because the number of derivatives in a growth vertex is fixed by the source through which the mediator enters. Its coefficient generalizes from $d^{abc}$ to traces that contain $M$, and one consequence is that the vanishing of the spin-0 growth vertex for two dark flavors, noted below, is lifted in proportion to the mass difference. I expect the results for the charged dark pions to change by factors of order one through the kinematics and the loss of the neutral states, and I have not scanned this case.

\subsection{Classification by source}\label{sec:classification}
I consider a single mediator that is a singlet of the SM and couples to a gauge-invariant dark operator of lowest dimension. A spin-0 mediator must in addition be a singlet of the dark flavor group. One that is not mixes with the dark pions of the same quantum numbers through the term of \cref{eq:L2} that is linear in both, and they inherit its decays to the SM. The candidates are a dark-quark bilinear $\bar q\,\Gamma Tq$ with $\Gamma\in\{1,i\gamma_5,\gamma_\mu,\gamma_\mu\gamma_5,\sigma_{\mu\nu}\}$ and $T$ a dark-flavor matrix, a dark-gluon operator $G\tilde G$ or $GG$, or the dark vacuum angle. A mediator coupled to a bilinear is one of the sources $\srcs$, $\srcp$, $\srcv_\mu$, $\srca_\mu$ or $\srct_{\mu\nu}$ promoted to a field, and the dark-gluon operators reduce to these through the axial and trace anomalies of the dark sector \cite{georgi_manifesting_1986,Donoghue:1990xh}. A mediator of spin $1/2$ cannot couple linearly to dark pions alone, and a massive spin-2 field coupled to the energy--momentum tensor has no vertex with an odd number of dark pions at leading order. With a dark vacuum angle it can convert dark pions through their cubic self-coupling, but its couplings are of dimension five and its seeds are dominated by the reheat temperature, so it is not a candidate for an insensitive relic density. The classification by source is therefore complete for a single mediator under these assumptions.

Two selection rules restrict the growth vertex, which has one mediator and three dark pions. The non-anomalous Lagrangian is even under intrinsic parity, so a scalar or vector source couples to an even number of dark pions and a pseudoscalar or axial source to an odd number. A scalar or vector can therefore change the dark-pion number by one only through the anomalous sector, or if parity is broken in the dark sector. In addition, every growth vertex of a spin-0 mediator that is a singlet of the dark flavor group is proportional to the symmetric symbol $d^{abc}$, which vanishes for $N_f=2$. With two dark flavors only a vector can drive the growth, in analogy with $\omega\to3\pi$ in QCD.

A mediator $\phi$ that couples to the pseudoscalar density with strength $m_q/(N_f\Lambda)$, or that is the phase of the dark-quark mass, contributes $\mathcal{X}\supset2Bm_q\,i\phi/(N_f\Lambda)$. Expanding \cref{eq:L2} to third order in the dark pions gives
\begin{equation}
  \mathcal L\supset-\frac{\lambda_3}{6}\,\phi\,d^{abc}\dpi^a\dpi^b\dpi^c,\qquad \lambda_3=\frac{\mpi^2}{N_f\Lambda\fpi}, \label{eq:growth_ps}
\end{equation}
a vertex without derivatives.

A mediator $\varphi$ that couples to the scalar density multiplies the dark-quark mass, $\mathcal{X}=2Bm_q(1+\varphi/\Lambda_\varphi)$, and its leading vertex has two dark pions,
\begin{equation}
  \mathcal L\supset-\frac{\mpi^2}{2\Lambda_\varphi}\,\varphi\,\dpi^a\dpi^a . \label{eq:scalar_pair}
\end{equation}
There is no vertex with three. A dark vacuum angle $\thd$ changes this. It gives the mass term of the dark pions a cubic self-coupling proportional to $\tan(\thd/N_f)$, and the scalar inherits the derivative-free vertex
\begin{equation}
  \mathcal L\supset-\frac{\lambda_3}{6}\,\varphi\,d^{abc}\dpi^a\dpi^b\dpi^c,\qquad \lambda_3=\frac{\mpi^2\tan(\thd/N_f)}{\Lambda_\varphi\fpi}. \label{eq:growth_theta}
\end{equation}
A scalar coupled to $GG$ inherits the same vertex when $\thd\neq0$, through the dark-quark-mass part of the trace anomaly \cite{Donoghue:1990xh}, and is a variant of this portal.

A vector $V_\mu$ that couples with strength $g$ to the current of a generator $T$ has a vertex with two dark pions at order $p^2$ for the dark pions charged under $T$, and no vertex with three. The WZW term of the dark sector supplies one,
\begin{equation}
  \mathcal L\supset-\frac{N_c\,g}{24\pi^2\fpi^3}\,\frac{A_T^{abc}}{6}\,\epsilon^{\mu\nu\rho\sigma}V_\mu\,\partial_\nu\dpi^a\partial_\rho\dpi^b\partial_\sigma\dpi^c,
  \qquad
  A_T^{abc}=\frac{12}{N_f}f^{abc}\langle T\rangle+2\,\mathcal E^{abc;g}\langle T\lambda^g\rangle , \label{eq:wzw}
\end{equation}
with $\mathcal E^{abc;g}=f^{bce}d^{aeg}+f^{cae}d^{beg}+f^{abe}d^{ceg}$. The first term couples the dark-baryon-number component of $T$ and is the Goldstone--Wilczek current \cite{Goldstone:1981kk}. The second couples a traceless generator and exists for $N_f\geq3$. With the quark charge matrix and the pions of QCD, \cref{eq:wzw} reproduces the $\gamma\to3\pi$ amplitude $N_c e/(12\pi^2\fpi^3)$ \cite{Hoferichter:2025lcz}.

A dark vacuum angle opens a second way for a vector to convert dark pions. The vertex with two dark pions and the cubic self-coupling of the dark pions combine into $V\dpi\to\dpi\dpi$ by dark-pion exchange in the $s$, $t$ and $u$ channels. For a traceless generator the sum of the three diagrams is gauge invariant by itself and needs no contact term. For $N_f=3$ and $T=\lambda_3/2$ or $\lambda_8/2$ the squared amplitude, averaged over the initial and summed over the final dark flavors and summed over the polarizations of the vector, is
\begin{equation}
  \frac58\,\frac{g^2\mpi^4\tan^2(\thd/N_f)}{\fpi^2}\left[\frac{m_V^2(m_V^2-2\mpi^2)}{D_sD_tD_u}-\sum_{x=s,t,u}\left(\frac{4}{D_x}+\frac{4\mpi^2-m_V^2}{D_x^2}\right)\right],\qquad D_x=x-\mpi^2 . \label{eq:growth_vtheta}
\end{equation}
It is proportional to the square of the dark-quark mass and falls as $1/s$ at high energy. A vector coupled to dark baryon number has no vertex with two dark pions, so the vacuum angle does not give it such an amplitude.

An axial vector $\mathcal{A}_\mu$ coupled to a traceless generator has the order-$p^2$ vertex
\begin{equation}
  \mathcal L\supset\frac{g}{6\fpi}\,\mathcal{A}^\mu\,\langle T[\Pi,[\Pi,\partial_\mu\Pi]]\rangle,\qquad\Pi=\dpi^a\lambda^a, \label{eq:growth_axial}
\end{equation}
with one derivative. For a dark-flavor singlet it vanishes. The singlet current is anomalous, and its longitudinal mode is the ALP coupled to the dark gluons of \cref{sec:alp}. Finally, the tensor source first appears at order $p^4$ \cite{Cata:2007ns}. One of the four operators of that order, with a free low-energy constant, already contains a vertex with three dark pions and two of their momenta. The mediator enters the source as the field strength of a spin-1 particle, so the vertex has three derivatives, as for the vector.

The axial vector gains no exchange amplitude from the vacuum angle. The angle breaks parity but preserves dark charge conjugation, under which a vertex of the axial vector with two dark pions must be symmetric in them. Such a vertex is proportional to the divergence of the field and vanishes on shell.

\subsection{Power counting and the three regimes}\label{sec:counting}
A two-body process whose amplitude scales with energy as $E^{d-4}$ has a rate density proportional to $T^{2d-4}$. The seed yield per e-fold of temperature and the growth rate per Hubble time therefore scale, above all masses, as
\begin{equation}
  \frac{dY_{\rm seed}}{d\ln T}\propto T^{n_s},\qquad \gamma(T)\equiv\frac{\Gamma_{\rm growth}}{H}\propto T^{n_g},
  \qquad n_{s,g}=2d_{s,g}-9 , \label{eq:counting}
\end{equation}
where $d_s$ and $d_g$ are the dimensions of the seed and growth vertices, counting fields and derivatives. A renormalizable vertex has $n=-1$, and its rate per Hubble time is largest at the lowest temperature at which the reaction is open. A vertex of dimension five or more has $n\geq1$ and is dominated by the reheat temperature, as in the ultraviolet freeze-in of ref.~\cite{elahi_ultraviolet_2015}.

Dark pions produced at temperature $T$ are multiplied by $e^{E(T)}$, where $E(T)=\int_{-\infty}^{\ln T}\gamma\,d\ln T'$ is the growth exponent accumulated below $T$. The integral converges because the growth rate falls exponentially below a temperature $T_*$ of order the mediator and dark-pion masses, and the power laws of \cref{eq:counting} hold above it. I write $E\equiv E(\TRH)$ for the exponent received by the earliest dark pions. The slope at fixed couplings is
\begin{equation}
  \Sloc(\TRH)=\frac{W(\TRH)}{\int^{\TRH}W\,d\ln T},\qquad
  W=\frac{dY_{\rm seed}}{d\ln T}\,e^{E(T)},\qquad \frac{d\ln W}{d\ln T}=n_s+\gamma(T). \label{eq:W}
\end{equation}
Three regimes follow from the signs of the two exponents. The asymptotic forms below are derived in \cref{app:slopes}.

If the seed is ultraviolet, $n_s>0$, the integrand $W$ rises towards $\TRH$ and $\Sloc\simeq n_s+\gamma(\TRH)$. The relic density is at least as sensitive as the seed alone.

If the seed is infrared and the growth ultraviolet, $n_s<0<n_g$, the exponent is $E=\gamma(\TRH)/n_g$ for a power law, and for $\gamma\gg|n_s|$
\begin{equation}
   \Sloc\simeq n_gE+n_s-n_g . \label{eq:slopeuv}
\end{equation}
The growth acts on the dark pions that exist within a fraction $1/n_g$ of an e-fold of $\TRH$. Lowering $\TRH$ by one e-fold reduces the exponent from $E$ to $e^{-n_g}E$. Hence $S\simeq(1-e^{-n_g})\ln A$ for a seed that does not depend on $\TRH$, and a larger value otherwise. For $n_g\geq3$ this is $\ln A$ to within five percent. For $n_g=1$ it would be $0.63\ln A$. The one case is a transverse axial vector, whose growth is dominated by the longitudinal polarization with $n_g=3$ once the amplification is large.

If seed and growth are both infrared, $n_s,n_g<0$, then with $u=\gamma(\TRH)/|n_g|\simeq E\,(T_*/\TRH)^{|n_g|}$ and $r=n_s/n_g$
\begin{equation}
  \Sloc=\frac{|n_g|\,u^r e^{-u}}{\Gamma(r,u)}\ \xrightarrow{\ n_s=n_g=-1\ }\ E\,\frac{T_*}{\TRH} , \label{eq:slope}
\end{equation}
where $T_*$, of order $\mpi$, is the temperature at which the growth stops. A dark pion is multiplied by nearly the same factor whenever it was made above $T_*$. The relic density depends on $\TRH$ only through the small difference in the exponent received by the earliest dark pions.

\begin{figure}[t]
  \centering
  \includegraphics[width=0.74\textwidth]{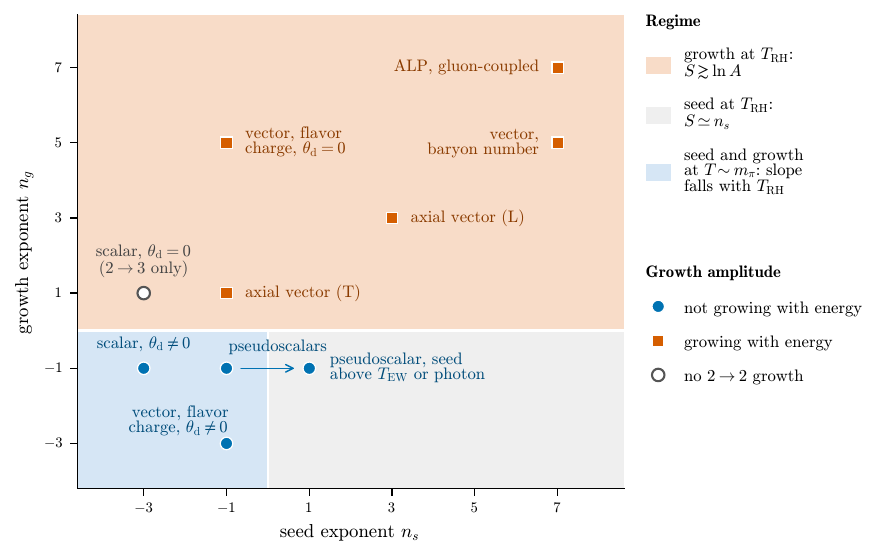}
  \caption{Portals in the plane of the seed exponent $n_s$ and the growth exponent $n_g$ of \cref{eq:counting}. The three shaded regions are the regimes of \cref{sec:counting}. In the blue quadrant seed and growth are both dominated by temperatures of order the dark-pion mass, and the slope $\Sloc$ falls as the reheat temperature rises. The arrow shows the seed of a pseudoscalar that is produced through an SM fermion coupling, which becomes an operator of dimension five above the electroweak crossover. The vector coupled to a dark flavor charge appears twice, without and with a dark vacuum angle. For the axial vector, T and L denote transverse and longitudinal polarizations.}
  \label{fig:exponents}
\end{figure}

Only the last regime combines a large amplification with a small slope. It requires a growth amplitude that does not rise with energy, $d_g\leq4$. The dark pions are Goldstone bosons, and without the explicit breaking of their shift symmetry every dark pion in the amplitude brings a power of momentum. An amplitude that does not rise with energy is therefore proportional to the dark-quark mass. Exponential growth with a relic density that is insensitive to the reheat temperature thus requires a growth amplitude proportional to the dark-quark mass spurion. The spurion can enter in two ways. In \cref{eq:growth_ps,eq:growth_theta} the mediator couples through it, as a pseudoscalar density, as a phase of the dark-quark mass, or as a scalar density in the presence of a dark vacuum angle. A contact vertex of a spin-1 mediator always needs a dark-pion momentum or an $\epsilon$ tensor to absorb its index and has $d_g\geq5$. In \cref{eq:growth_vtheta} the spurion enters instead through the cubic self-coupling of the dark pions. The amplitude then falls as $1/E$, which corresponds to $d_g=3$ and $n_g=-3$, up to a logarithm from forward scattering. \Cref{fig:exponents} places the portals in the plane of the two exponents, and \cref{tab:map} lists them.

\begin{table}[t]
  \centering\small
  \renewcommand{\arraystretch}{1.25}
  \begin{tabular}{@{}l@{\hskip 14pt}l@{\hskip 14pt}c@{\hskip 14pt}c@{\hskip 14pt}c@{\hskip 14pt}l@{}}
    \toprule
    mediator & couples to & derivatives & $n_g$ & $n_s$ & section \\
    \midrule
    \multicolumn{6}{@{}l}{\emph{mass-spurion portals}} \\
    ALP, mass phase & phase of $m_q$ & 0 & $-1$ & $-1$ & \ref{sec:alp} \\
    noncompact pseudoscalar & $\bar q\,i\gamma_5 q$ & 0 & $-1$ & $-1$ or $+1$ & \ref{sec:pyk} \\
    CP-even scalar, $\thd\neq0$ & $\bar qq$ & 0 & $-1$ & $-3$ & \ref{sec:theta} \\
    vector, flavor charge, $\thd\neq0$ & $\bar q\gamma_\mu Tq$ & exchange & $-3$ & $-1$ & \ref{sec:vtheta} \\
    \midrule
    \multicolumn{6}{@{}l}{\emph{portals with derivative growth}} \\
    ALP, gluon-coupled & $G\tilde G$ & 4 & $7$ & $7$ & \ref{sec:alp} \\
    vector, dark baryon number & $\bar q\gamma_\mu q$ & 3 & $5$ & $7$ & \ref{sec:gb} \\
    vector, flavor charge, $\thd=0$ & $\bar q\gamma_\mu Tq$ & 3 & $5$ & $-1$ & \ref{sec:vt} \\
    axial vector & $\bar q\gamma_\mu\gamma_5Tq$ & 1 & $1$, $3$ & $-1$, $3$ & \ref{sec:axial} \\
    \midrule
    \multicolumn{6}{@{}l}{\emph{no $2\to2$ growth, or growth with an unknown coefficient}} \\
    CP-even scalar, $\thd=0$ & $\bar qq$ & -- & -- & $-3$ & \ref{sec:nogrowth} \\
    tensor & $\bar q\sigma_{\mu\nu}q$ & 3 & $5$ & -- & \ref{sec:nogrowth} \\
    \bottomrule
  \end{tabular}
  \caption{Portals by the dark operator to which the mediator couples, with the number of derivatives in the leading growth vertex at high energy and the exponents of \cref{eq:counting}. For the vector with a vacuum angle the growth proceeds by dark-pion exchange, and its amplitude falls with energy. The seed exponent refers to the seed that dominates at high $\TRH$. For the gluon-coupled ALP the entries describe the four-derivative terms that take over above a few dark-pion masses, and for the axial vector the two values refer to transverse and longitudinal polarizations. Spin-0 mediators and the vector coupled to a dark flavor charge need $N_f\geq3$ for the growth, and the vector coupled to dark baryon number needs $N_f\geq2$. The dark-baryon-number current is normalized as $\bar q\gamma_\mu q/N_c$.}
  \label{tab:map}
\end{table}

\subsection{The seed-to-growth ratio}\label{sec:zeta}
The exponents decide whether a portal can realize the mechanism. How far it gets is decided by a second quantity. For the mass-spurion portals the direct seed is $\phi\phi\to\dpi\dpi$, with a dimensionless coupling $\lambda_2$ defined by the contact term $(\lambda_2/4)\phi^2\dpi^a\dpi^a$ or by the amplitude at threshold. Seed and growth then compete in a definite way. The relic density bounds the seed and hence $\lambda_2$ from above, while the growth exponent is proportional to $\lambda_3^2$. The amplification that a portal can reach is therefore controlled by the ratio
\begin{align}
    \zeta\equiv\frac{\lambda_2}{\lambda_3^2} , \label{eq:zeta}
\end{align}
with $E\propto\lambda_2/\zeta$ at a given seed. A small $\zeta$ is favorable.

A one-line estimate makes this quantitative. If the direct seed dominates, the relic yield is $Y\simeq c\,\lambda_2^2e^{E}$ with $E=\kappa\lambda_3^2$, so that the relic condition reads
\begin{equation}
  E+2\ln E\simeq{\rm const}-2\ln\zeta ,\qquad \frac{\partial E}{\partial\ln\zeta}\simeq-\frac{2}{1+2/E} . \label{eq:zeta_estimate}
\end{equation}
The amplification follows the exponent up to a term of order one. Two portals with the same kinematics and the same $\mpi$ but different $\zeta$ therefore differ by about two e-folds of amplification per e-fold of $\zeta$, and the portal with the smaller $\zeta$ wins. The constant depends on the dark-pion mass as $-2\ln\mpi$, which is as strong a dependence as that on $\zeta$. The largest amplifications therefore belong to the lightest dark pions that the limits on the mediator allow.

The value of $\zeta$ is a property of the portal and not a free parameter. If the mediator is a compact field, periodicity fixes $\zeta=(\fpi/\mpi)^2$. A large growth exponent then needs a small hierarchy between $\LD$ and $\mpi$. By \cref{eq:slope}, however, a small slope needs $\TRH\gg\mpi$, which within the range of validity of the chiral description needs a large hierarchy. If the mediator is not compact, $\zeta$ is generated by a loop, is of order $0.1$ and depends on the hierarchy only logarithmically, so the two requirements decouple. This is the origin of the ordering among the mass-spurion portals in \cref{fig:headline}. Calibrated on the mass-phase ALP at $\fpi/\mpi=4$, where $\zeta=16$ and the scans give $\ln A=10.9$, \cref{eq:zeta_estimate} predicts $\ln A$ between $19$ and $21$ at the same $\mpi$ for the values $\zeta\simeq0.17$ to $0.06$ of the noncompact pseudoscalar. The largest values found in \cref{sec:pyk} lie one to two e-folds below, at somewhat larger dark-pion masses. For an ALP at $\fpi/\mpi=30$ the estimate is $\ln A\approx4.6$. It is about one e-fold too low there, as the scans give $6.2$ and $4.4$ at $\fpi/\mpi=24$ and $44$.

\subsection{Portals without growth}\label{sec:nogrowth}
Two entries of \cref{tab:map} are not pursued further. A CP-even scalar coupled to the dark-quark mass in a parity-conserving dark sector has no $2\to2$ growth at any order, because four spinless particles admit no parity-odd invariant. Growth through $\varphi\dpi\to3\dpi$ has $n_g=1$ and is negligible at relic couplings, so the portal gives ordinary freeze-in. A tensor-coupled mediator has an ultraviolet growth vertex with an unknown coefficient and belongs with the derivative portals.

The mediator can also be a boson of the SM, coupled to the dark quarks through an irrelevant operator \cite{Cheng:2021kjg} or through mixing with a dark gauge boson \cite{Cheng:2024hvq}. The Higgs boson coupled through $|H|^2\bar qq$ is a CP-even scalar in this classification, the $Z$ boson an axial-vector source, and the hypercharge boson with a dipole coupling a tensor source. These cases have no free mediator mass, and their couplings are constrained directly by the invisible widths of the Higgs and $Z$ bosons. More to the point, none of them has a growth amplitude proportional to the dark-quark mass unless the dark sector has a vacuum angle, in which case the Higgs boson is a special case of the scalar of \cref{sec:theta}. I do not consider them separately.

\section{Mass-spurion portals}
\label{sec:spurion}

\subsection{Compact pseudoscalar: the axion-like particle}\label{sec:alp}
An ALP $a$ with decay constant $f_a$ couples to the dark quarks, in the basis in which it does not multiply the dark-gluon operator $G\tilde G$, through
\begin{align}
    \mathcal{L}_{aq} = -\left(m_q\,e^{ia/N_ff_a}\,\bar q_Lq_R+{\rm h.c.}\right) + c\,\frac{\partial_\mu a}{2N_ff_a}\,\bar q\gamma^\mu\gamma_5q . \label{eq:alp}
\end{align}
The coefficient $c$ is an input of the effective theory. An ALP that couples only through the dark gluons has $c=1$ after the axial rotation that removes it from $G\tilde G$ \cite{georgi_manifesting_1986}. An ALP that is the phase of the dark-quark mass and nothing else has $c=0$. I call the first the gluon-coupled and the second the mass-phase ALP, where the gluons are those of the dark sector. The names are introduced here for convenience and are not those of the literature on ALP mediators of dark pions \cite{kamada_axionlike_2017,hochberg_strongly_2018}. At leading order the dark pions do not distinguish the two, because the singlet axial current does not overlap with the dark pions, and
\begin{align}
    \mathcal{L}\supset\frac{\lambda_2}{4}\,a^2\,\dpi^a\dpi^a-\frac{\lambda_3}{6}\,a\, d^{abc}\,\dpi^a\dpi^b\dpi^c,\qquad
    \lambda_2 = \frac{\mpi^2}{N_f^2 f_a^2},\qquad
    \lambda_3 = \frac{\mpi^2}{N_f f_a \fpi}. \label{eq:vertices}
\end{align}
The first vertex is the seed $aa\to\dpi\dpi$ and the second the growth $\dpi a\to\dpi\dpi$. Both amplitudes are constants, so $n_s=n_g=-1$ and both processes operate at $T\sim\mpi$. Periodicity relates them, $\zeta=\fpi^2/\mpi^2$.

The dark quarks induce an ALP mass $\mpi\fpi/(\sqrt{2N_f}f_a)=\sqrt{N_f/2}\,\lambda_3(\fpi/\mpi)^2\mpi$. On the amplified solutions of the scans ($\ln A>1$) it is below $6$~MeV. An ALP that light and in equilibrium with the SM is excluded \cite{sabti_refined_2020,depta_robust_2020}.\footnote{A light ALP that never thermalizes could still drive the growth. This lies outside the scope of \cref{sec:scope}.} I therefore treat $m_a$ as an independent parameter. This is the situation in which the shift symmetry is broken by a second source in addition to the dark quark masses, for instance a further confining gauge group or an explicit mass term, and that source dominates the mass. On the amplified solutions $m_a$ exceeds the induced mass by a factor of at least $380$. At the largest hierarchies of the scan the induced mass can reach tens of GeV, but those solutions are not amplified.

The mass matters for the mechanism in one respect. For $m_a>3\mpi$ the decay $a\to3\dpi$ opens. It is a seed of first order in $\lambda_3^2$, as is the growth exponent, and it is not suppressed by a second small coupling. The relic condition then forces $\lambda_3^2$ to a value at which the growth exponent is of the order of the observed yield itself. The scans sample the mass ratios $m_a/\mpi=3.1$ and $3.5$ above the threshold (and $4.5$ and $6$ for the pseudoscalar of \cref{sec:pyk}). On every solution at these ratios the amplification is $\ln A<10^{-4}$. The decay rate vanishes at threshold as a power of $m_a-3\mpi$, so a narrow band above $3\mpi$ is not resolved by the grid. Outside it the mechanism requires $m_a<3\mpi$.

The ALP must also couple to the SM to be in equilibrium. I consider a photon coupling $(\gag/4)\,aF\tilde F$, with a rate $\Gamma_a=c_{\rm th}\gag^2T^3$ that I compute at leading order from Primakoff scattering, annihilation and inverse decays \cite{Bolz:2000fu,cadamuro_cosmological_2012,Bouzoud:2024bom}, and alternatively a coupling to electrons through the phase of the electron mass. These two represent the generic cases of a coupling to gauge bosons and a coupling to fermions. The photon coupling is an operator of dimension five and opens a seed $\gamma\gamma\to a^*\to3\dpi$ with $n_s=1$, which competes with the infrared seed at large $\TRH$. The electron coupling behaves as a renormalizable Yukawa coupling below the electroweak crossover and opens no ultraviolet seed there. Couplings to SM gluons or quarks would thermalize the ALP more efficiently, but in the mass range of interest they are subject to the strong limits from rare decays of kaons and $B$ mesons. Couplings to the weak gauge bosons change the photon seed above the crossover, with little effect on the amplification of the mass-phase ALP. An ALP that couples only to electrons and to dark pions was studied in ref.~\cite{Fiorentino:2026dea}. There the ALP keeps the dark pions in equilibrium with the SM, the relic density is set by the freeze-out of a thermalized dark sector, and a dark vacuum angle opens heavier ALP masses. Here the same mediator acts with much smaller couplings to the dark sector, which never equilibrates, and the relic density is set by the growth.

Consider first the mass-phase ALP. For $c=0$ every ALP interaction carries a factor of the dark-quark mass, at every chiral order. The operators of order $p^4$ give the on-shell growth amplitude no correction that grows with energy. Their two-derivative structures enter symmetrically in the three dark pions, and on shell the sum $\sum_{i<j}q_i\cdot q_j=(m_a^2-3\mpi^2)/2$ is fixed. The dark-pion loops of the same order do give one, since two of the dark pions at the growth vertex can rescatter. Unitarity in the three channels and the leading-order amplitude for $\dpi\dpi\to\dpi\dpi$ determine it, and well above the masses the growth amplitude is multiplied by
\begin{equation}
  1-\frac{1}{4\LD^2}\big[s\ln(-s)+t\ln(-t)+u\ln(-u)\big] , \label{eq:rescattering}
\end{equation}
where $s$, $t$ and $u$ are the Mandelstam variables of a $2\to2$ process. The renormalization scale cancels because $s+t+u$ is fixed, which is why no operator is needed. To first order and averaged over angles, this lowers the growth rate by a fraction $s/(4\LD^2)$. For typical collisions at $\TRH=\LD/14$ that is about two percent. The scans do not include rescattering, which lies well within the error estimate of \cref{sec:scope}. At order $p^6$ local operators contribute as well. Those such as $\langle\chi_+h_{\mu\nu}h^{\mu\nu}\rangle$ contain a term linear in $a$ proportional to $\mpi^2d^{abc}\,a\,\dpi^a\,\partial_\mu\partial_\nu\dpi^b\,\partial^\mu\partial^\nu\dpi^c$, whose on-shell amplitude depends on $\sum_{i<j}(q_i\cdot q_j)^2$. Relative to the leading amplitude it is of order $s^2/\LD^4$. The seed receives an energy-growing correction from the operators of order $p^4$, which multiply the seed amplitude by $1+k(s-2\mpi^2)/\LD^2$. The coefficient is $k=0.25$ if the low-energy constants of the dark sector take their QCD values \cite{bijnens_mesonic_2014}. This correction acts as a seed with $n_s=3$ and takes over as $\TRH$ approaches $\LD$, which happens early when the hierarchy $\fpi/\mpi$ is small.

\begin{figure}[t]
  \centering
  \includegraphics[width=\textwidth]{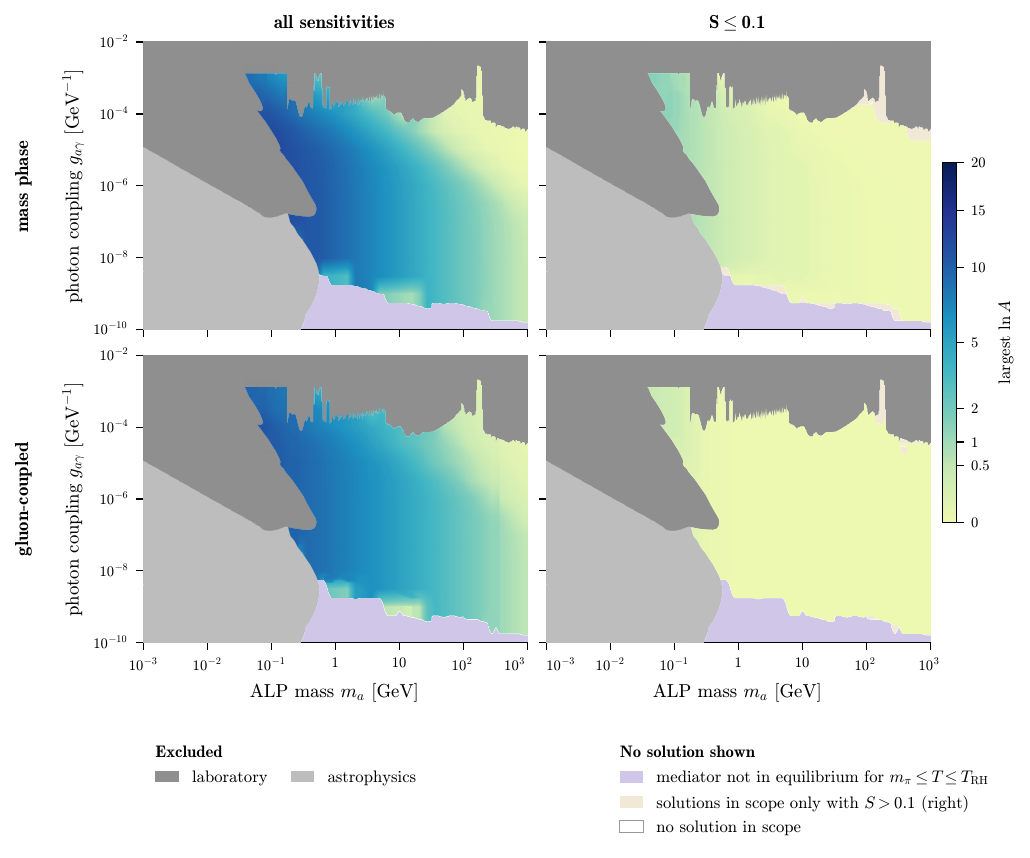}
  \caption{Parameter space of the ALP with a photon coupling, for the mass-phase ALP (top) and the gluon-coupled ALP (bottom). Grey regions are excluded by the limits of \cref{app:limits}, shaded by the class of limit. Color shows the largest amplification among the relic solutions in scope at each mass and coupling, maximized over the dark-pion mass with $m_a<3\mpi$, the hierarchy $\fpi/\mpi$ and the reheat temperature. The left column admits all sensitivities and the right column only $S\leq0.1$. The color scale is the same in all figures of this kind and is stretched at small $\ln A$. The map is interpolated between scan cells for display and the limits are drawn over it (\cref{app:numerics}). In the right column the pale tint marks solutions in scope that all have $S>0.1$. In the violet region the mediator falls below equilibrium between $\mpi$ and $\TRH$ for every dark-pion mass and reheat temperature of the scan, and no relic solution is claimed. White regions inside the frame contain no relic solution in scope.}
  \label{fig:master_alp}
\end{figure}

\Cref{fig:master_alp} shows the parameter space. Relic solutions with a thermal and allowed ALP exist for masses above about $0.04$~GeV, where the ALP escapes the supernova and beam-dump limits, and amplified ones for photon couplings between $3\times10^{-10}$ and $10^{-3}$~GeV$^{-1}$. The amplification is largest for masses between $0.06$ and $1$~GeV. Its dependence on the hierarchy shows the competition anticipated in \cref{sec:zeta}. It is largest at the smallest hierarchies in scope, $\fpi/\mpi\simeq1.9$, where it reaches $\ln A=12.5$. There $\LD\simeq14\,\mpi$, so the reheat temperature cannot exceed the dark-pion mass by more than a few tens of percent, and $S$ is above $10$. Amplification by more than one e-fold with $S\leq1$ appears from $\fpi/\mpi\simeq13$, and with $S\leq0.1$ only near $\fpi/\mpi\simeq100$. At still larger hierarchies the growth is too weak. The largest amplification is $\ln A=1.7$ at $S\leq0.1$ and $4.5$ at $S\leq1$. An electron coupling in place of the photon coupling removes the ultraviolet seed and raises these values to $2.7$ and $5.5$.

The reactions among the dark pions act on these solutions in two ways, both of which the limit on $\TRH/\LD$ keeps small. At small hierarchies each seeded dark pion splits into several. This raises $\ln A$ by about a tenth or less on most of the amplified solutions and by at most $2.7$. A small sensitivity requires $\TRH\gg\mpi$, and dark pions made at such temperatures are energetic enough to split. Splitting is more effective the higher the reheat temperature, so it acts like an additional ultraviolet seed and raises $S$, by up to a third where the splitting is faster than the expansion.

The gluon-coupled ALP behaves differently, although its leading-order vertices are the same. For $c\neq0$ the derivative coupling of \cref{eq:alp} enters the chiral Lagrangian as an external singlet axial field \cite{kaiser_large_2000} and produces, at order $p^4$, contact terms without a factor of the dark-quark mass,
\begin{align}
    \mathcal{L}_4\supset{}&\frac{4c^2}{N_f^2f_a^2\fpi^2}\left[c_s\,(\partial a)^2(\partial\dpi^a)^2+c_t\,(\partial a\cdot\partial\dpi^a)^2\right]
    -\frac{8c\,c_3}{N_ff_a\fpi^3}\,d^{abc}\,(\partial a\cdot\partial\dpi^a)(\partial\dpi^b\cdot\partial\dpi^c). \label{eq:L4}
\end{align}
The coefficients are $c_s=N_fL_1+L_3$, $c_t=N_fL_2+2L_3$ and $c_3=L_3$ in terms of the low-energy constants $L_i$ of the order-$p^4$ chiral Lagrangian \cite{gasser_chiral_1985}. Relative to the leading amplitudes these terms are of order $L_i\,s^2/(\mpi^2\fpi^2)$. The usual chiral suppression $s/\fpi^2$ is multiplied by $s/\mpi^2$, so they take over at $\sqrt{s_\times}\sim L_i^{-1/4}\sqrt{\mpi\fpi}$, near the geometric mean of the dark-pion mass and decay constant and far below the dark confinement scale. For the hierarchies of the scan this corresponds to temperatures between a few and a few tens of $\mpi$, and its dependence on $\fpi$ is the reason why the hierarchy matters for this portal. They are calculable terms of the effective theory, not a sign of its breakdown, and I include them. The dark-sector values of the $L_i$ are not known. I use those of QCD \cite{bijnens_mesonic_2014}, and I have rerun the scan lines that carry the largest amplification with each coefficient set to zero and to twice its QCD value (\cref{app:numerics}). With an external singlet axial source, further low-energy constants that are suppressed at large $N_c$ can contribute to the same structures \cite{kaiser_large_2000}. The variation of $c_3$ also stands in for them. Without $c_3$ the four-derivative growth is absent. On the lines rerun, before the finer scan of \cref{sec:comparison} raises the entry to $11.5$, the largest amplification falls from $11.1$ to $9.5$ if $c_3$ vanishes and rises to $13.0$ if it is doubled, while the changes of $c_s$ and $c_t$ move it by at most $0.6$. The entries at $S\leq1$ and $S\leq0.1$ change by at most $0.7$.

Above the takeover the growth is driven by a vertex of dimension eight, $n_g=7$. The dark pions it produces are energetic and convert again, and the solutions follow \cref{eq:slopeuv}. The lower row of \cref{fig:master_alp} shows the consequence. The amplification reaches $\ln A=11.5$, and it stays above $8$ for hierarchies up to more than a thousand. It comes with $S>1$ once $\ln A$ exceeds three, and with $S\geq\ln A$ once it exceeds eight. The splitting of the energetic dark pions contributes up to three e-folds. The largest amplification with $S\leq1$ is $\ln A=2.5$, and with $S\leq0.1$ it is $0.5$. The gluon-coupled ALP is thus a derivative portal in the sense of \cref{sec:counting}.

\subsection{Noncompact pseudoscalar}\label{sec:pyk}
The limitation of the ALP is the relation $\zeta=\fpi^2/\mpi^2$, and that relation is a consequence of periodicity. A real pseudoscalar $a$ without a shift symmetry has a linear coupling,
\begin{align}
    \mathcal{L} \supset -m_q\,\bar q q - i\,\frac{m_q}{N_f\Lambda_a}\,a\,\bar q\gamma_5 q - \tfrac12 m_a^2 a^2 . \label{eq:pyk}
\end{align}
Pseudoscalars with Yukawa couplings are familiar as mediators of fermionic dark matter, and a heavy pseudoscalar with a Yukawa coupling to dark quarks has been used, through its mixing with a dark meson, to motivate a decay portal of dark showers at colliders \cite{Knapen:2021eip}. I am not aware of its use for the production of dark pions. The models of refs.~\cite{kamada_axionlike_2017,hochberg_strongly_2018,Fiorentino:2026dea} couple the mediator as a phase.

In the chiral Lagrangian the mass source becomes $2Bm_q[1+ia/(N_f\Lambda_a)]$. The term linear in $a$ is that of the ALP, so the growth vertex is \cref{eq:growth_ps} with $\lambda_3=\mpi^2/(N_f\Lambda_a\fpi)$. Its corrections are those of the mass-phase ALP, of relative order $s/\LD^2$ from rescattering (\cref{eq:rescattering}) and $s^2/\LD^4$ from local operators. They are negligible here, because the growth acts at $T\sim\mpi$ and $\LD$ exceeds $\mpi$ by orders of magnitude on the insensitive solutions. The difference lies in the seed. There is no term $a^2\dpi^2$ at order $p^2$, and the direct seed $aa\to\dpi\dpi$ first appears at order $p^4$ through the constants $L_7$ and $L_8$ and through dark-pion loops built from two growth vertices,
\begin{align}
    \zeta(s,t) = 32\big[L_8^r(\mu)+N_f L_7\big] - \frac{N_f^2-4}{32\pi^2 N_f}\left[2+2\ln\frac{\mpi^2}{\mu^2}+\bar J(t)+\bar J(u)\right] . \label{eq:zetaeff}
\end{align}
Here $\bar J(t)=\int_0^1dx\,\ln[1-x(1-x)\,t/\mpi^2]$ is the finite part of the dark-pion loop and $\mu$ the renormalization scale. The divergence is absorbed by $L_8$ with its known coefficient \cite{gasser_chiral_1985,Bijnens:2009qm}. I take $N_c=3$ and the QCD values of the constants from ref.~\cite{bijnens_mesonic_2014} at $\mu=\LD$. The chiral logarithm then dominates, and it makes $\zeta$ grow with the hierarchy, by $0.021$ per e-fold of $\LD/\mpi$. Thermally averaged, $\zeta\simeq0.06$ at $\LD=10^2\,\mpi$, $0.11$ at $10^3\,\mpi$ and $0.17$ at $1.3\times10^4\,\mpi$. The uncertainty of the constants adds about $-0.02$ and $+0.04$. A further uncertainty concerns $N_c$. The constant $L_7$ is saturated by $\eta'$ exchange, and since $m_{\eta'}^2\propto N_f/N_c$, $N_fL_7$ grows faster with $N_c$ than $L_8$ and enters with the sign opposite to the logarithm. For a dark sector with more colors $\zeta$ can therefore be smaller, through a partial cancellation, or larger. For a compact field the ratio is larger by the factor $(\fpi/\mpi)^2/\zeta$, more than two orders of magnitude at $\fpi/\mpi=4$ and nine at $10^4$.

The hierarchy enters the solutions in no other way as long as the dark pions do not react with one another. The smallest hierarchy in scope thus has the smallest $\zeta$ and gives the largest amplification. I therefore evaluate $\zeta$ at $\LD=15\,\TRH$ for each reheat temperature, and at $\LD=10^2\,\mpi$ where $15\,\TRH$ is smaller than that. Below $10^2\,\mpi$ the uncertainty of the constants is comparable to $\zeta$ itself, and for the photon coupling introduced below it would shift $\ln A$ by more than one e-fold, so I do not use smaller hierarchies. The amplification of the electron coupling is unaffected by this choice, and that of the photon coupling without a bound on $S$ would rise by at most $0.4$. The smallest values of $\zeta$ are then not available together with a small sensitivity. The solutions with the largest amplification at $S\leq0.1$ have $\TRH\gtrsim0.9\times10^3\,\mpi$, where $\zeta$ is at least $0.17$. The scale $\LD$ belongs to the dark sector and not to the history, so $\zeta$ is held fixed together with the couplings when $\TRH$ is varied in \cref{eq:S}.

Two further properties follow from the absence of periodicity. First, the mass $m_a$ is not protected, and it is a free parameter here. I return to this in \cref{sec:uv}. Second, the hierarchy $\fpi/\mpi$ enters the relic solution, which depends on $\lambda_3$ and the seed couplings, only through the logarithm in $\zeta$. The decay constant sets $\LD$, which can be placed above any reheat temperature of interest, so the condition $\TRH\leq\LD/15$ restricts this portal only through $\zeta$. The reactions among the dark pions, whose rates fall as $\fpi^{-8}$ or faster, are almost absent at $\LD\geq10^2\,\mpi$. On the most amplified solutions the full equations raise $\ln A$ by less than $0.1$ and $S$ by a few percent, and they leave the entry at $S\leq0.1$ unchanged. This portal thus escapes the constraint that limits all the others. A dark vacuum angle reintroduces a dependence on the hierarchy and must be small (\cref{sec:uv}).

\begin{figure}[p]
  \centering
  \includegraphics[width=0.9\textwidth]{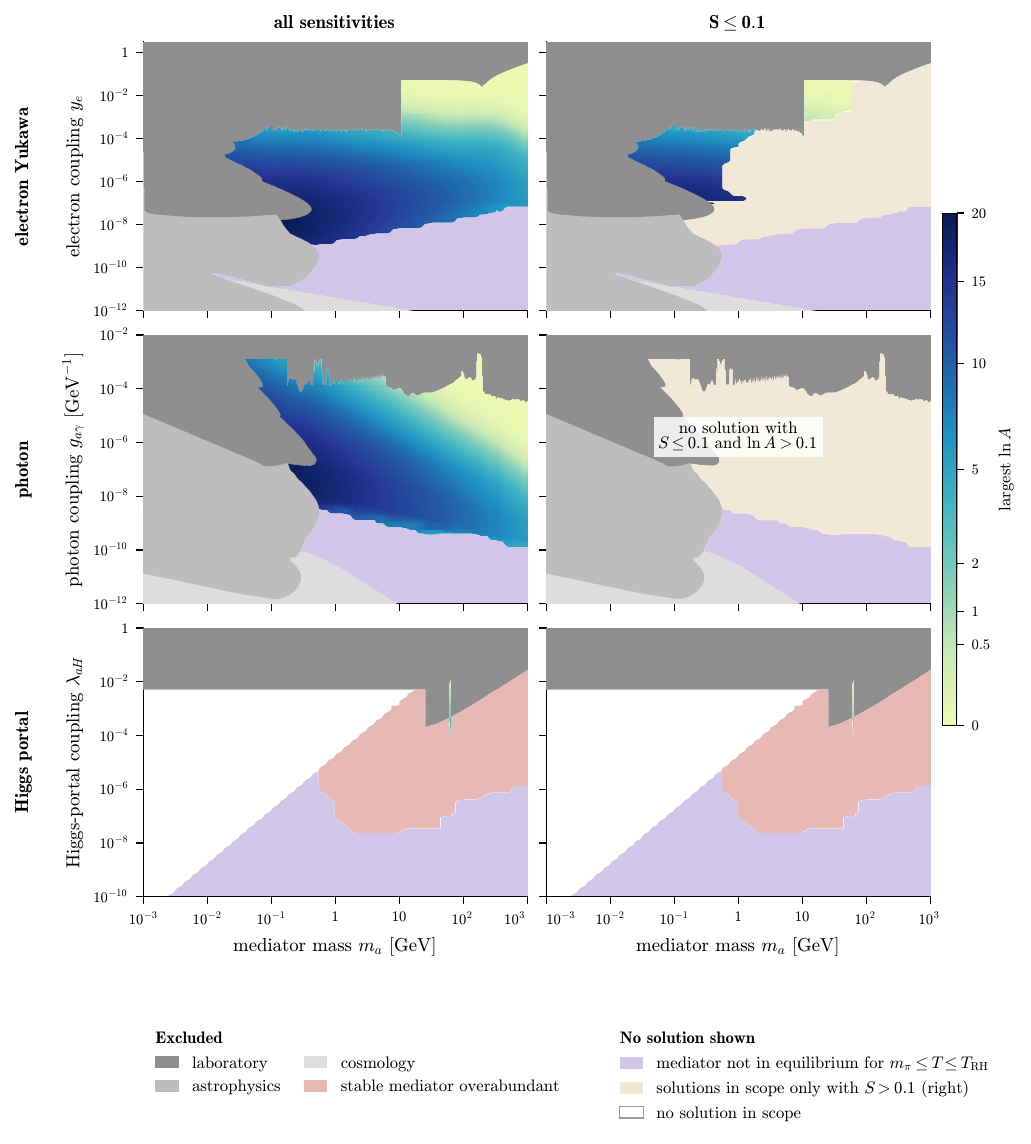}
  \caption{Parameter space of the noncompact pseudoscalar for three couplings to the SM: an electron Yukawa coupling (top), a photon coupling (middle) and a Higgs-portal coupling (bottom). Grey regions are excluded by the limits of \cref{app:limits}. Color shows the largest amplification among the relic solutions in scope at each mediator mass and coupling, maximized over the dark-pion mass with $m_a<3\mpi$ and the reheat temperature. The left column admits all sensitivities and the right column only $S\leq0.1$. The map is interpolated between scan cells for display and the limits are drawn over it (\cref{app:numerics}). In the right column the pale tint marks solutions in scope that all have $S>0.1$. In the violet region the mediator falls below equilibrium between $\mpi$ and $\TRH$ for every dark-pion mass and reheat temperature of the scan, and no relic solution is claimed. For the Higgs portal, the Higgs invisible width excludes the top of the panel, direct detection (\cref{sec:pyk}) the wedge above 10~GeV, and the overabundance of the stable mediator the red cells. The only solutions left are those in the narrow window below $m_a=m_h/2$. It is a gap between the limits that appears here as a thin colored strip, and \cref{fig:window_hp} enlarges it. White regions inside the frame contain no relic solution in scope. For the Higgs portal below a few GeV most points there have no relic solution, and the others overclose the universe or are not in equilibrium. The top row ends at $y_e=3.16$, the last value of the scan below the perturbative bound $\sqrt{4\pi}$.}
  \label{fig:master_ps}
\end{figure}

The SM coupling supplies a second seed and determines the dependence on reheating. I consider three choices, shown in the three rows of \cref{fig:master_ps}.

The first is a Yukawa coupling to a lepton, $-iy_e\,a\,\bar e\gamma_5e$. Dark pions are produced through an off-shell mediator, $e^+e^-\to a^*\to3\dpi$. This seed is renormalizable, $n_s=-1$, and the mediator is kept in equilibrium by inverse decays, Compton scattering and annihilation at a rate per Hubble time proportional to $y_e^2/T$. The situation changes above the electroweak crossover at $\TEW\simeq160$~GeV, where a singlet couples to leptons only through the operator $a\,\bar LHe_R$ of dimension five. The off-shell mediator is then produced together with a Higgs or gauge boson, as in $e^+e^-\to H\,a^*$ and $eH\to e\,a^*$ with $a^*\to3\dpi$, and the seed grows with temperature, $n_s=1$. It exceeds the renormalizable one by a factor of about $(4T^2/\pi^2v^2)\ln(T^2/9\mpi^2)$. The portal therefore sits in the infrared quadrant of \cref{fig:exponents} for $\TRH<\TEW$ and leaves it above.

Below the crossover the slope follows \cref{eq:slope}, and amplification and sensitivity decouple. The amplification is set by the seed coupling $y_e$, which can be made small, and the sensitivity by $\TRH/\mpi$. The top row of \cref{fig:master_ps} shows the result. The amplification grows towards small $y_e$ until the direct seed $aa\to\dpi\dpi$, whose size is set by $\zeta$, takes over, and below that coupling it no longer depends on $y_e$. In scope, however, the mediator must be in equilibrium up to $\TRH$. Every thermalization process of the electron coupling, inverse decays, Compton scattering and annihilation below the crossover and the processes of $\bar LHe\,a$ above it, has a rate per Hubble time that falls with temperature, so the condition is set at $\TRH$ and requires a larger $y_e$ the higher $\TRH$. The largest amplification in scope at $S\leq0.1$ is $\ln A=17.0$, at $\mpi=0.133$~GeV, $m_a=2.1\,\mpi$ and $y_e=1.8\times10^{-7}$. It is reached with $S=0.096$ at $\TRH=8.9\times10^2\,\mpi=119$~GeV, below the crossover. This solution lies close to the plateau. The direct seed supplies three quarters of its relic density, and both seeds have nearly the same sensitivity. Smaller couplings along the same scan line would raise $\ln A$ by no more than half an e-fold. Between $2.3\times10^{-8}$ and $1.7\times10^{-7}$ they are excluded by the beam dump E137 \cite{Eberhart:2025lyu}, and below that the mediator is not in equilibrium at high temperature. The solution thus lies just above the edge of that limit, but it does not hinge on it. If the edge were at twice the coupling, the largest amplification at $S\leq0.1$ would be $16.7$. Lighter dark pions would be amplified more, but they need lighter mediators, which the limits exclude at the couplings that equilibrium requires. The value of $\ln A$ is thus set by $\zeta$ and by the lightest dark pion that thermalization and the limits together allow. The minimum rate of the solution is $1.15$ times the Hubble rate. Requiring a rate three or ten times the Hubble rate at every temperature lowers the largest amplification at $S\leq0.1$ to $16.7$ or $16.2$. More than fifteen e-folds at $S\leq0.1$ are found for $y_e$ between $1.8\times10^{-7}$ and $1.2\times10^{-6}$, mediator masses between $0.07$ and $1.1$~GeV and reheat temperatures between $20$~GeV and $1.1$~TeV, a region that lies above the reach of beam dumps and below that of collider searches. Larger amplifications, up to $20.0$, are found in scope at lower reheat temperatures, with $S$ above one.

The results quoted are for the electron, which I take as the reference because it admits the lightest mediators and because its loop-induced photon coupling is suppressed by $m_e^2/m_a^2$. A coupling to the muon gives a similar amplification, $\ln A=17.3$ at $S\leq0.1$ and $19.4$ overall, and a coupling to the tau gives $14.9$ and $18.4$. A coupling proportional to the fermion masses reaches $19.5$, but no amplified solution in scope has $S\leq0.1$.

The second choice is a photon coupling $(\gag/4)aF\tilde F$ as the only SM coupling. The seed $\gamma\gamma\to a^*\to3\dpi$ has $n_s=1$, and the same operator thermalizes the mediator most efficiently at the highest temperature. Its rate per Hubble time is smallest at low temperature, between one and four $\mpi$ on the amplified solutions and often near the QCD crossover, where the number of relativistic species changes. Thermalization there requires a coupling large enough that the ultraviolet seed is appreciable. Amplified solutions in scope exist, with $\ln A$ up to $19.5$, but their slope levels off at the exponent of the seed. The largest amplification at $S\leq1$ is $\ln A=17.7$, and no amplified solution has $S\leq0.1$, as the empty panel of \cref{fig:master_ps} shows. The solutions with $S\leq1$ have $S$ between $0.6$ and $1$, and the entry at $S\leq1$ depends on the inputs more than the others (\cref{sec:comparison}). It also lies close to the edge of equilibrium, with a smallest rate of $2.1$ times the Hubble rate at $T\simeq0.4$~GeV.

The third choice is a Higgs-portal coupling $-\lah a^2|H|^2$. This operator is renormalizable at all temperatures. Its seeds are $HH^\dagger\to a\,a^*$ above the crossover and $h\to a\,a^*$ below, with $a^*\to3\dpi$ in both cases. They have $n_s=-1$, so the relic density would stay insensitive to $\TRH$ above the electroweak scale, where the Yukawa portal does not. The difficulty is the mediator itself. With only this coupling it is stable for $m_a<3\mpi$ and makes up a part of the dark matter. In scope it is in equilibrium at $T=\mpi$, so its abundance $\Omega_a$ follows from the freeze-out of $aa\to{\rm SM}$, as for scalar singlet dark matter \cite{Cline:2013gha}. The reactions with the dark pions do not change it, because the dark pions are far less abundant than the mediator while these reactions are fast.

\begin{figure}[t]
  \centering
  \includegraphics[width=0.92\textwidth]{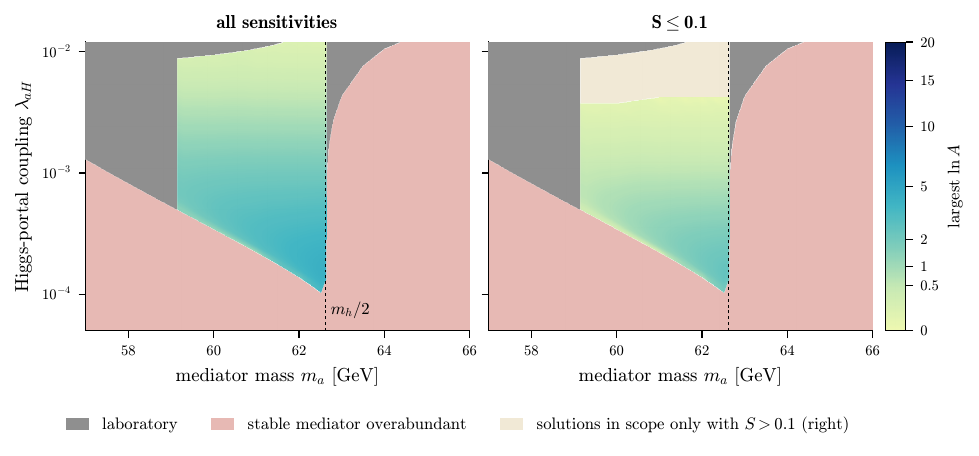}
  \caption{Enlargement of the bottom row of \cref{fig:master_ps} around $m_a=m_h/2$, with a linear mass axis. Below the resonance the annihilation of the mediator is so efficient that its share of the dark matter is too small for direct detection to exclude it. This opens the window between $59$~GeV and $m_h/2$, which is bounded from above by the invisible width of the Higgs boson and from below by the overabundance of the mediator. The grey regions to the left and right of it are excluded by direct detection. Colors are as in \cref{fig:master_ps}.}
  \label{fig:window_hp}
\end{figure}

The coupling at which the mediator alone would be all of the dark matter exceeds the limits from direct detection and from the invisible width of the Higgs boson at every mass of the scan, except just below $m_a=m_h/2$, where the annihilation is resonant. Direct detection proceeds through Higgs exchange, with $\sigma_{\rm SI}=\lambda_{hs}^2f_N^2\mu_N^2m_N^2/(4\pi m_h^4m_a^2)$, $\lambda_{hs}=2\lah$ and $f_N=0.30$. I weight this cross section with the share of the mediator in the dark matter and apply the limit of LZ \cite{LZ:2024zvo}. Since $\Omega_a$ falls approximately as $\lah^{-2}$, the weighted cross section hardly depends on $\lah$, and larger couplings do not evade the limit. What remains is a window at $59~{\rm GeV}\lesssim m_a\lesssim m_h/2$ and $\lah\gtrsim10^{-4}$ (\cref{fig:window_hp}). There I require that dark pions and mediator together give the observed density, $\Omega_\dpi+\Omega_a=\Omega_{\rm DM}$, and $A$ and $S$ refer to the dark pions. A larger $\lah$ reduces $\Omega_a$ but strengthens the seed, and the amplification is largest where each species supplies about half of the density. It reaches $\ln A=2.4$ at $S\leq0.1$ and $4.2$ without a bound on $S$. The calculation of $\Omega_a$ assumes kinetic equilibrium during freeze-out, which can fail near the resonance and change the abundance by up to an order of magnitude \cite{Binder:2017rgn}. A factor of two in $\Omega_a$ changes $\ln A$ by about half an e-fold. An error of a factor of ten would therefore move the entries of \cref{tab:summary} by more than one e-fold, and this uncertainty is not part of the errors given there.

The Higgs portal is therefore best viewed as a seed for a pseudoscalar that is thermalized and made unstable by a small additional coupling such as the Yukawa coupling above. In that combination it would extend the insensitive region of the Yukawa portal to reheat temperatures above the crossover.

\subsection{CP-even scalar with a dark vacuum angle}\label{sec:theta}
A vacuum angle $\thd$ of the dark gauge group is a free parameter of any confining sector without a massless quark, and in a dark sector it need not be small \cite{Draper:2018tmh}. A nonzero dark vacuum angle has been used before to widen the parameter space of an ALP portal to dark pions \cite{Fiorentino:2026dea}. The angle breaks parity. A scalar $\varphi$ that multiplies the dark-quark mass, $\mathcal{X}=2Bm_q e^{i\thd/N_f}(1+\varphi/\Lambda_\varphi)$, then has both the vertex with two dark pions of \cref{eq:scalar_pair} and the vertex with three of \cref{eq:growth_theta}. Together with the cubic self-coupling of the dark pions they give the growth amplitude
\begin{equation}
  \mathcal M(\varphi\dpi^a\to\dpi^b\dpi^c)=-\lambda_3 d^{abc}\left[1+\frac{\mpi^2}{s-\mpi^2}+\frac{\mpi^2}{t-\mpi^2}+\frac{\mpi^2}{u-\mpi^2}\right] , \label{eq:theta_growth}
\end{equation}
a contact term and three dark-pion poles. It approaches a constant at high energy, so $n_g=-1$. The poles reduce the thermally averaged growth exponent to about half of the contact value.

The pair seed $\varphi\varphi\to\dpi\dpi$ proceeds by dark-pion exchange through the vertex of \cref{eq:scalar_pair}. It is forward peaked, its cross section falls as $1/s^2$, and $n_s=-3$. At threshold, for a scalar heavier than the dark pions, the exchange gives
\begin{align}
    \zeta\simeq \frac{2\mpi^2}{m_\varphi^2}\,G^2,\qquad G\equiv\frac{\fpi/\mpi}{\tan(\thd/N_f)} ,
\end{align}
so that $\zeta$ equals $G^2$ at $m_\varphi=\sqrt2\,\mpi$ and lies within a factor of two of it up to $m_\varphi=2\mpi$. At a given mass ratio the solutions depend on $\fpi/\mpi$ and $\thd$ only through $G$. The scalar is thus a mass-spurion portal of the compact type. The growth is strongest at a small hierarchy and at $\thd$ near $\pi$, where for $N_f=3$ the factor $\tan^2(\thd/N_f)$ reaches three and lowers $\zeta$ relative to that of the ALP. What distinguishes the scalar from the ALP is the seed. With $n_s=-3$ the seed is deeply infrared and as long as the dark pions do not split the slope falls as $\TRH^{-3}$, so a small sensitivity is reached within a few e-folds of $\TRH$ above $\mpi$.

The scalar couples to the SM by mixing with the Higgs boson, with angle $\vartheta$. The mixing thermalizes it through the Yukawa couplings of the SM fermions and opens the seed $f\bar f\to(\varphi,h)^*\to\dpi\dpi$. This seed is enhanced near the Higgs pole and raises the slope for $\TRH$ between about $10$~GeV and $\TEW$. Above the crossover the mixing is replaced by the trilinear coupling $\varphi H^\dagger H$ and the seed drops. A mediator heavier than two dark pions decays into them at a rate that exceeds the growth rate by a factor of order $G^2$, and the portal then gives ordinary freeze-in. No solution with $m_\varphi>2\mpi$ is amplified.

\begin{figure}[t]
  \centering
  \includegraphics[width=\textwidth]{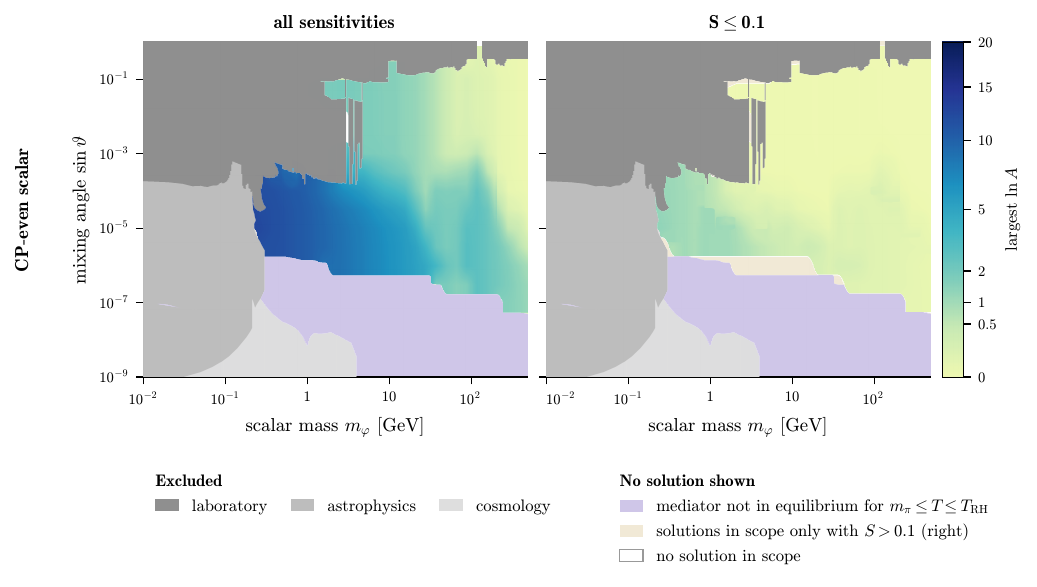}
  \caption{Parameter space of the CP-even scalar with a dark vacuum angle, in the plane of its mass and its mixing angle with the Higgs boson. Grey regions are excluded by the limits of \cref{app:limits}, including the supernova limits of refs.~\cite{Joseph:2026sne,Hardy:2024gwy} below $0.30$~GeV. The narrow gaps in them near 3.1 and 3.7~GeV are in the compilation of ref.~\cite{Winkler:2018qyg} and coincide with the $J/\psi$ and $\psi(2S)$ masses, where searches in $B$ decays veto the dimuon mass. The region shaded as cosmology at small mixing is the bound on the lifetime from nucleosynthesis \cite{Fradette:2017sdd,Winkler:2018qyg}. Color shows the largest amplification among the relic solutions in scope, maximized over the dark-pion mass with $m_\varphi<2\mpi$, the hierarchy $\fpi/\mpi$, the dark vacuum angle and the reheat temperature. The left panel admits all sensitivities and the right panel only $S\leq0.1$. The map is interpolated between scan cells for display and the limits are drawn over it (\cref{app:numerics}). In the right panel the pale tint marks solutions in scope that all have $S>0.1$. In the violet region the mediator falls below equilibrium between $\mpi$ and $\TRH$ for every dark-pion mass and reheat temperature of the scan, and no relic solution is claimed. White regions inside the frame contain no relic solution in scope. The frame ends at the heaviest scalar of the scan, $m_\varphi=1.5\times316$~GeV.}
  \label{fig:master_scalar}
\end{figure}

\Cref{fig:master_scalar} shows the parameter space. Amplification by more than three e-folds requires $\sin\vartheta\lesssim10^{-3}$, below which the exchange seed dominates over the mixing seed, and it is largest for scalar masses between $0.2$ and $1$~GeV. Mixing angles in this range are open for masses above $0.21$~GeV, between the limits from rare decays of kaons and $B$ mesons and those from beam dumps. For lighter scalars supernovae exclude the mixing angles that laboratory searches leave open \cite{Joseph:2026sne,Hardy:2024gwy}. This relies on the calculation in which the scalar is trapped only at larger mixing (\cref{app:limits}). With the other one a window would open between $0.1$ and $0.2$~GeV, and the largest amplification there would be higher by about one e-fold. Equilibrium up to $\TRH$ is maintained by the mixing alone down to $\sin\vartheta\sim10^{-6}$ for $\TRH$ below the crossover, and above it by the trilinear coupling to $|H|^2$ that the mixing implies. The amplification grows with the dark vacuum angle, from $\ln A\simeq9$ at $\thd=\pi/2$ to $13$ at $\thd=0.999\pi$.

The largest values need a small $G$ and hence a low dark confinement scale, where $\TRH\leq\LD/10$ confines the reheat temperature to the neighborhood of $\mpi$. This is also where the dark pions react most readily with one another, because the vacuum angle opens $2\dpi\to3\dpi$ at order $p^2$. The splitting raises $\ln A$ by up to two there, and at larger hierarchies it raises the sensitivity. The largest amplification is $\ln A=1.9$ at $S\leq0.1$, near $\fpi/\mpi\simeq72$, and $4.3$ at $S\leq1$, near $\fpi/\mpi\simeq30$. A quartic coupling $\lambda_q\varphi^2|H|^2$ in addition to the mixing does not help. It adds the seed $HH^\dagger\to\varphi\varphi$. With the linear equation I have rescanned the lines that carry the largest amplification in each cell of the parameter plane with $\lambda_q$ between $10^{-4}$ and $5\times10^{-3}$, the largest value that the invisible width of the Higgs boson allows for $m_\varphi<m_h/2$. These lines do not include the finer scan of \cref{sec:comparison}, which raises the entry at $S\leq0.1$ from $1.4$ to the $1.9$ quoted above, while the splitting changes it by less than $0.1$. Already at $\lambda_q=10^{-4}$ the largest $\ln A$ at $S\leq0.1$ falls from $1.4$ to $0.3$. At $S\leq1$ it falls from $4.3$ to $3.7$, and to $3.2$ at $\lambda_q=5\times10^{-3}$. Without a bound on $S$ it falls by $0.7$. For $\lambda_q=3\times10^{-2}$ no solution is amplified.

\subsection{Vector with a dark flavor charge and a dark vacuum angle}\label{sec:vtheta}
A vector that couples to a traceless generator of the dark flavor group is the standard mediator of dark-pion models, and \cref{sec:vt} treats it at $\thd=0$. With a dark vacuum angle it is also a mass-spurion portal. The growth of \cref{eq:growth_vtheta} is infrared, with $n_g=-3$. The seeds $VV\to\dpi\bar\dpi$ and $f\bar f\to V^*\to\dpi\bar\dpi$ are those of \cref{sec:vt}, with $n_s=-1$, so the slope falls with the reheat temperature. For $n_s=-1$ and $n_g=-3$, \cref{eq:slope} gives $\Sloc\simeq1.1\,E^{1/3}\,T_*/\TRH$ at large $\TRH$ for dark pions at the temperature of the bath. The solutions with $S\leq1$ are more sensitive, for two reasons. The dark pions are colder than the bath, and those made earliest are the coldest. Since the growth rate falls with energy, they are multiplied by a larger factor than the others, which roughly doubles $S$. In addition, $S$ is the average of $\Sloc$ over the e-fold below $\TRH$, where the slope is larger than at $\TRH$ itself. For $T_*=\mpi$ the formula lies below the values of $S$ at the entries of \cref{tab:summary} with $S\leq0.1$ and $S\leq1$ by factors of about three and five.

The seed-to-growth ratio is again of the compact type. The pair seed is proportional to $g^4$ and the growth rate to $g^2\mpi^4\tan^2(\thd/N_f)/\fpi^2$, so the amplification is controlled by the same combination $G=(\fpi/\mpi)/\tan(\thd/N_f)$ as for the scalar, and $G^2$ takes the place of $\zeta$. Gauge invariance ties seed and growth to one coupling in the way periodicity does for the ALP.

I have solved the full equations for this portal with $N_f=3$, with \cref{eq:growth_vtheta} added to the growth through the WZW term, which hardly contributes, and with the limits, the condition of equilibrium and the treatment of the late decays of the neutral dark pion of \cref{sec:vt}. The scan covers the same parameters as those of the other portals (\cref{app:numerics}). The limit on the reheat temperature is also kept at $\LD/16$. There the error from the higher chiral orders is $0.3$ on the largest amplification and negligible at bounded $S$, where the growth takes place far below $\LD$.

\begin{figure}[t]
  \centering
  \includegraphics[width=\textwidth]{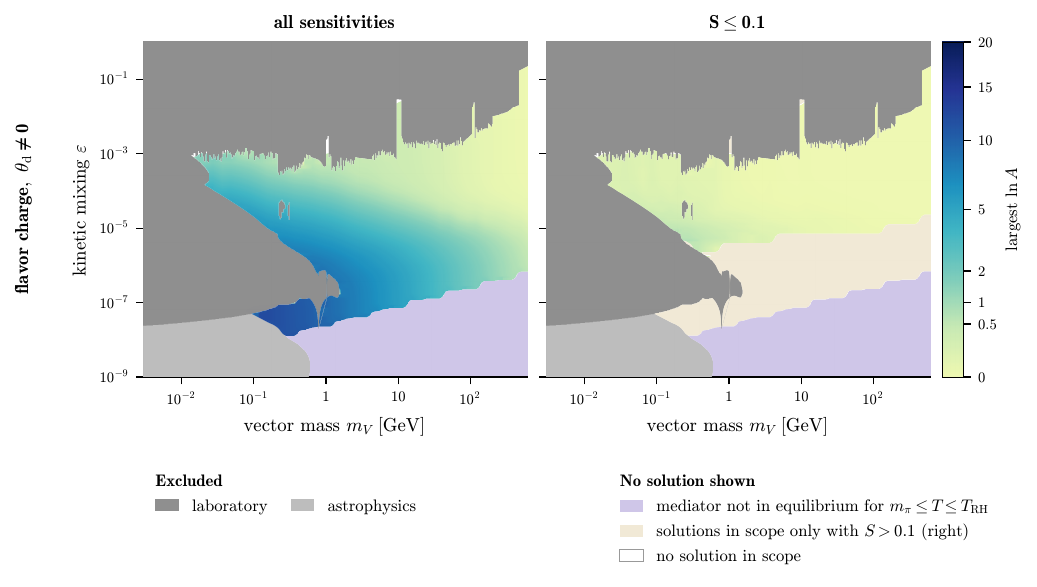}
  \caption{As \cref{fig:master_scalar}, for the vector coupled to a traceless dark flavor charge at $\thd\neq0$, in the plane of its mass and its kinetic mixing with the photon. Color shows the largest amplification among the relic solutions in scope, maximized over the dark-pion mass with $m_V<2\mpi$, the hierarchy $\fpi/\mpi$, the dark vacuum angle and the reheat temperature. Below $2\mpi$ the vector decays to SM particles, and the limits shown are those for visible decays. The narrow gaps in them near $1$, $10$ and $100$~GeV are mass ranges without a limit from these searches. The first two lie at the masses of the $\phi$ and $\Upsilon$ resonances.}
  \label{fig:master_vtheta}
\end{figure}

The result is close to that of the scalar. \Cref{fig:master_vtheta} shows the parameter space. Amplification by more than three e-folds occurs for $\varepsilon$ between $1.5\times10^{-8}$ and $2\times10^{-4}$ and vector masses between about $0.03$ and $30$~GeV, and it is largest for masses between $0.1$ and $0.7$~GeV, in the gap between the limits from beam dumps and supernovae and the edge of equilibrium. At larger $\varepsilon$ the seed $f\bar f\to V^*\to\dpi\bar\dpi$ takes over and the amplification fades. It grows with the dark vacuum angle, by about three e-folds between $\thd=\pi/2$ and $0.999\pi$.

Without a bound on $S$ the amplification reaches almost thirteen e-folds, at the smallest hierarchy in scope and $\TRH=\mpi$. A small sensitivity needs a larger hierarchy, $\fpi/\mpi\simeq28$ for $S\leq1$ and $66$ for $S\leq0.1$, and the amplification falls to four e-folds and to less than one (\cref{tab:summary}). The conflict between growth and insensitivity is that of the other compact portals, and the vector stays far below the noncompact pseudoscalar. A vector heavier than $2\mpi$ decays into dark pions, and this seed exceeds the growth as it does for the scalar. No solution there has $\ln A$ above $0.5$. The lightest vectors, with $m_V=0.3\,\mpi$, leave no solution in scope. The neutral dark pion then decays into two of them with a lifetime excluded by nucleosynthesis and the cosmic microwave background.

\section{Portals with derivative growth}
\label{sec:derivative}

A spin-1 mediator couples through the vector or axial source, and its contact vertex with three dark pions carries at least one derivative. This section takes $\thd=0$, where these vertices alone drive the growth. The one exception at $\thd\neq0$ was treated in \cref{sec:vtheta}. By \cref{sec:counting} the growth then acts on the dark pions present at reheating. The gluon-coupled ALP belongs to the same class, but it shares its leading-order vertices with the mass-phase ALP and was treated with it in \cref{sec:alp}. For spin 1, three realizations cover the possibilities. In each the mediator couples to the SM through kinetic mixing $\varepsilon$ with the photon. In vacuum it is in equilibrium at temperature $T$ for $\varepsilon\gtrsim4\times10^{-8}\,(T/{\rm GeV})^{1/2}$ \cite{davighi_topological_2026}. In the plasma the photon has a self-energy $\Pi_T$, about $0.1\,T^2$ above a few GeV and smaller at lower temperatures, where fewer charged particles are present. It reduces the effective mixing of a vector with $m_\phi^2\ll\Pi_T$ and the rate by the factor $m_\phi^4/|m_\phi^2-\Pi_T|^2$ \cite{Redondo:2008ec,Xu:2025darkphotons}. Light vectors at high temperature therefore need a larger mixing. Since the growth acts at the reheat temperature, I require equilibrium with this factor at $T=\TRH$ (\cref{sec:scope}).

\subsection{Vector coupled to dark baryon number}\label{sec:gb}
The most economical vector portal gauges the baryon number of the dark sector,
\begin{align}
    \mathcal{L} \supset e_B\,X_\mu\,j_B^\mu - \frac{\varepsilon}{2}\,X_{\mu\nu}F^{\mu\nu} + \tfrac12 m_X^2 X_\mu X^\mu , \label{eq:gb}
\end{align}
with $j_B^\mu=\bar q\gamma^\mu q/N_c$, so that a dark baryon has unit charge.
It has been studied for the freeze-out of dark pions by semi-annihilation through the topological current \cite{davighi_topological_2026}. Read backwards, that process is the growth $\dpi X\to\dpi\dpi$. The dark pions carry no dark baryon number, so nothing couples them to $X$ at order $p^2$. Below the dark confinement scale the current is the Goldstone--Wilczek current, and the only vertex is the first term of \cref{eq:wzw},
\begin{align}
    \mathcal{L}_{X\dpi^3} = -\frac{e_B}{12\pi^2 \fpi^3}\, f^{abc}\,\epsilon^{\mu\nu\rho\sigma}\,
    X_\mu\,\partial_\nu\dpi^a\,\partial_\rho\dpi^b\,\partial_\sigma\dpi^c . \label{eq:gbvertex}
\end{align}
It is fixed by anomaly matching and independent of $N_c$. The vertex has dimension seven, so the growth cross section rises as $s^2$ and the rate per Hubble time as $T^5$.

There are three seeds. Pairs are produced by $XX\to\dpi\dpi$ through operators of order $p^6$ whose coefficients are known by dimensional analysis only. I adopt the normalization of ref.~\cite{davighi_topological_2026}, which gives a yield proportional to $\TRH^7$. The kinetic mixing gives $f\bar f\to X^*\to3\dpi$, with a yield proportional to $\varepsilon^2\TRH^5$. Finally, for $m_X>3\mpi$ the decay $X\to3\dpi$ makes dark pions at $T\sim m_X/3$ independently of $\TRH$. It is the one infrared seed of the portal.

\begin{figure}[t]
  \centering
  \includegraphics[width=\textwidth]{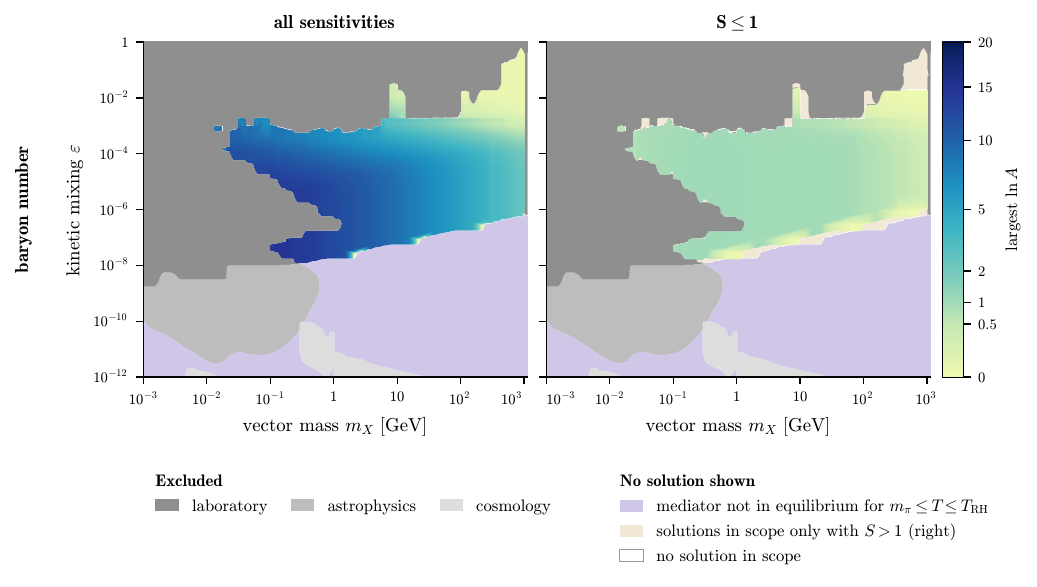}
  \caption{Parameter space of the vector coupled to dark baryon number, in the plane of its mass and its kinetic mixing. Grey regions are excluded by the limits of \cref{app:limits}, shaded by the class of limit. The limits drawn are those for visible decays, and cells in which every thermal solution of the scan is excluded are shaded with the laboratory limits. They apply above $m_X=3\mpi$ as well. At the mass ratio of the scan there, $3.5$, the relic coupling is so small that the vectors in scope decay almost only to SM particles. Color shows the largest amplification among the relic solutions in scope, maximized over the dark-pion mass, the hierarchy $\fpi/\mpi$ and the reheat temperature. The left panel admits all sensitivities and the right panel only $S\leq1$, where $\ln A\leq1$ throughout. Solutions with $S\leq1$ occur only at $m_X=3.5\,\mpi$, the one mass ratio of the scan above $3\mpi$, so that ratio sets the right panel, and the band just above the threshold is not resolved. Although the scan reaches $\mpi=3$~MeV, the only solutions in scope below $m_X\simeq20$~MeV are those of the small island near $17$~MeV, in a gap between the limits. The map is interpolated between scan cells for display (\cref{app:numerics}). In the right panel the pale tint marks solutions in scope that all have $S>1$. In the violet region the mediator is below equilibrium at $T=\TRH$ for every dark-pion mass and reheat temperature of the scan. The thermal-bath calculation does not apply there, and no relic solution is claimed. White regions inside the frame contain no relic solution in scope.}
  \label{fig:master_vecB}
\end{figure}

\Cref{fig:master_vecB} shows the parameter space. The amplification itself is not small. It reaches $\ln A=15.0$, at $\fpi/\mpi\simeq3.9$ and $\TRH$ close to $\mpi$, and still $12.9$ at reheat temperatures above $10\,\mpi$. The splitting of dark pions lowers it by up to $0.7$ at small hierarchies, because it cools the dark pions and the growth rate rises with their energy. The right panel shows what it costs. With $S\leq1$ the amplification is at most one e-fold everywhere in the plane, and with $S\leq0.1$ only solutions without amplification remain. These are ordinary freeze-in from the decay seed. Every solution with $\ln A>1$ has $S\geq\ln A$. The bound is saturated when the decay is the seed, which is the case $n_s<0<n_g$ of \cref{eq:slopeuv}. For vectors lighter than three dark pions, where only the ultraviolet seeds exist, $S\gtrsim6$ on every solution with $\ln A>1$. Parity and the neutrality of the dark pions under $X$ force three derivatives into the vertex that changes the dark-pion number. Exchange of the dark $\rho$ meson would change the growth rate by factors of order one for $T\gtrsim\LD/10$. The chiral description of this vertex thus degrades at lower temperatures than that of the spin-0 vertices, in line with the stricter limit of $\LD/28$ on the reheat temperature.

\subsection{Vector coupled to a traceless dark flavor charge}\label{sec:vt}
A vector that gauges a traceless generator $T$ of the dark flavor group is the standard mediator of dark-pion models \cite{Hochberg:2015vrg,Lee:2015gsa,Berlin:2018tvf,Harigaya:2016rwr,Braat:2023fhn}. Dark pions that do not commute with $T$ are charged, and at order $p^2$ they are produced in pairs as in scalar electrodynamics. The processes are $VV\to\dpi\bar\dpi$, $f\bar f\to V^*\to\dpi\bar\dpi$ through kinetic mixing, and $V\to\dpi\bar\dpi$ for $m_V>2\mpi$. These seeds are renormalizable, $n_s=-1$. The growth vertex is the second term of \cref{eq:wzw}, with three derivatives and $n_g=5$. This portal thus combines an infrared seed with an ultraviolet growth vertex, the second regime of \cref{sec:counting}.

Its solution requires resolving the dark flavors. The growth matrix is not proportional to the unit matrix in dark-flavor space, the seeds populate the charged dark pions only, elastic scattering $\dpi\dpi\to\dpi\dpi$ redistributes the dark flavors, and the neutral dark pion along $T^2$ decays to two vectors through the anomaly. For $N_f=3$ and $T=\lambda_3/2$ or $\lambda_8/2$ I solved the coupled number-density equations for the dark-flavor classes in two limits, without flavor conversion and with fast conversion. The relic couplings in the two limits differ by at most $0.45$ in $\ln\lambda_3^2$. Elastic scattering converts the flavors faster than the universe expands on the amplified solutions, so the results shown are for fast conversion, where every dark pion carries the flavor-averaged growth rate and the neutral dark pion along $T^2$ makes up one eighth of the dark matter. The anomalous decay of the neutral dark pion is slow for small $g$, and its products then inject energy during nucleosynthesis or recombination. I remove every solution whose neutral dark pion has a lifetime between $0.1$~s and $10^{13}$~s and makes up more than $10^{-7}$ of the dark pions, or a lifetime above $10^{13}$~s that is shorter than $10^{25}$~s times that fraction. Solutions for which the fraction is not resolved are removed as well. These conditions are cruder than a dedicated analysis of the injected energy, but they err on the side of exclusion.

\begin{figure}[t]
  \centering
  \includegraphics[width=\textwidth]{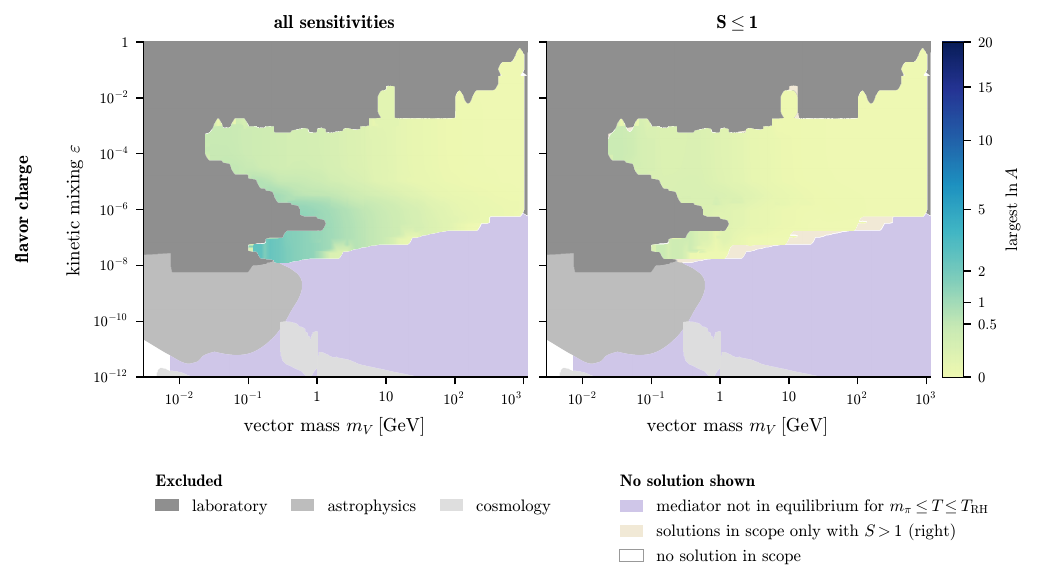}
  \caption{As \cref{fig:master_vecB}, for the vector coupled to a traceless dark flavor charge. The frame starts at the lightest vector of the scan, $3$~MeV. In the left panel the solutions with $\ln A>1$ lie at masses between $0.1$ and $1.5$~GeV and $\varepsilon$ between $3\times10^{-8}$ and $2\times10^{-6}$. They lie between the beam-dump limits and the edge of equilibrium. Solutions excluded by the late decays of the neutral dark pion (\cref{sec:vt}) are removed and leave their cells white.}
  \label{fig:master_vecT}
\end{figure}

The largest amplification is $\ln A=4.0$ (\cref{fig:master_vecT}), at $\fpi/\mpi\simeq2.2$ and $\TRH=\mpi$, and it comes with $S=9.6$. It falls steeply with the hierarchy, to $0.4$ at $\fpi/\mpi=10$. The reason is the efficiency of the order-$p^2$ seeds. They make the relic coupling small, and the growth could compete only at a reheat temperature close to $\LD$, where the leading chiral order is not reliable. Within the scope this portal therefore amplifies the least. The dark pions split faster than the universe expands on the solutions with $\ln A>1$, which raises $\ln A$ by up to $0.5$, and all of these solutions have $S>2\ln A$. With $S\leq1$ the amplification reaches $0.38$ and with $S\leq0.1$ it reaches $0.05$. The late decays of the neutral dark pion do not decide these values. On the amplified solutions its lifetime is $10^{39}$~s or longer.

\subsection{Axial vector}\label{sec:axial}
A massive vector that gauges a traceless axial generator of the dark quarks forbids a bare dark-quark mass, as does any chiral gauging \cite{Harigaya:2016rwr}. I take the dark-quark mass to come from a dark Higgs field with expectation value $v_\phi$, and $N_f=4$ with $T={\rm diag}(1,-1,1,-1)/2$. This generator has ${\rm Tr}\,T={\rm Tr}\,T^3=0$, so the gauging is free of anomalies (kinetic mixing adds none, since the dark quarks are singlets of the SM), and all dark quarks obtain their mass from the same dark Higgs field, which protects their degeneracy by an $S(U(2)\times U(2))_V\times\mathbb{Z}_2$ symmetry. For $N_f=2$ the balanced generator exists, but the growth vanishes among the dark pions that do not mix with the mediator, so $N_f=4$ is the smallest number of flavors for which it does not. The vector mass is $m_{\mathcal{A}}^2=g^2(v_\phi^2+f_T^2)$ with $f_T^2=2\fpi^2\langle T^2\rangle$, and the eaten Goldstone boson contains the dark pion along $T$ with weight $gf_T/m_{\mathcal{A}}$. On the amplified solutions this weight is about $10^{-3}$ or less. The orthogonal combination is then the dark pion along $T$ for all purposes, and I count it among the dark pions. The radial mode of the dark Higgs field is taken to be heavier than the reheat temperature. In unitary gauge the growth amplitude is the contact term of \cref{eq:growth_axial} alone. Its transverse part grows as $g\sqrt{s}/\fpi$ and its longitudinal part as $g\,s/(m_{\mathcal{A}}\fpi)$, so that $n_g=1$ and $3$.

One might expect the longitudinal mode to behave as a mass-phase ALP. It does not. By the equivalence theorem, which I have verified numerically on the amplitude, the longitudinal part is the energy-dependent amplitude of four dark pions, one of them the eaten one, and the derivative-free coupling to the phase of the dark-quark mass is a fraction of order $\mpi^2/s$ of it. Raising $v_\phi$ suppresses both parts alike. The pair seed from the seagull term has $n_s=-1$ for transverse and $+3$ for longitudinal polarizations, and the kinetic-mixing seed $f\bar f\to\mathcal{A}^*\to3\dpi$ has $n_s=1$.

\begin{figure}[t]
  \centering
  \includegraphics[width=\textwidth]{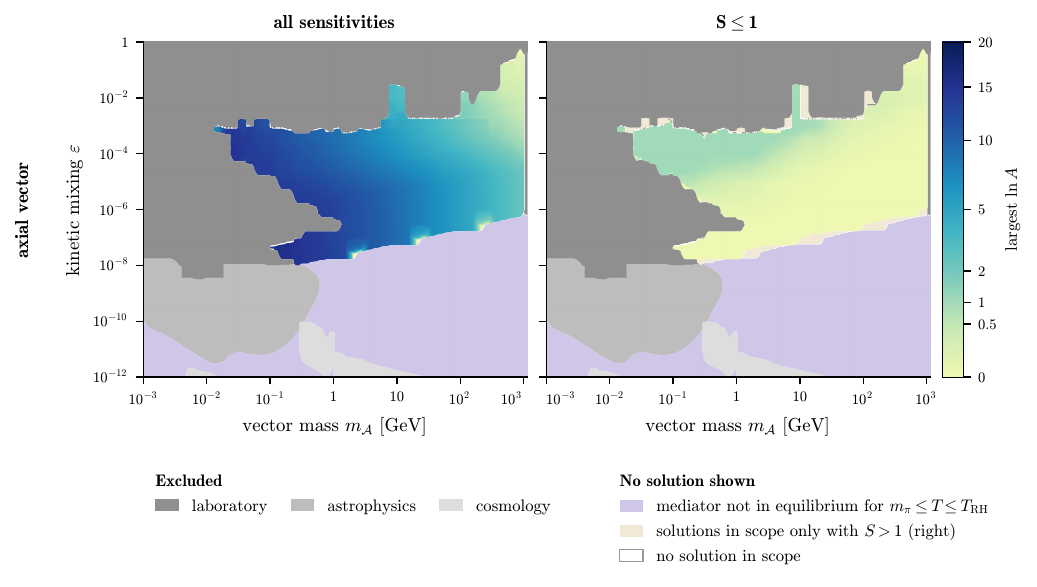}
  \caption{As \cref{fig:master_vecB}, for the axial vector with $N_f=4$. As there, the limits for visible decays apply at all mass ratios of the scan. The pale spots along the lower edge of the colored region in the left panel contain only unamplified solutions with $m_{\mathcal A}=3.5\,\mpi$. For these the dark pion is lighter at a given vector mass, and the mediator stays in equilibrium down to smaller $\varepsilon$.}
  \label{fig:master_axial}
\end{figure}

The scan confirms the placement on the ultraviolet side (\cref{fig:master_axial}). On the solutions with $\ln A>1$ the sensitivity is at least $\ln A$, and along each solution $\ln A$ rises with $\TRH$ up to $\TRH=\LD/20$. The largest value, $\ln A=15.9$, is reached at $\fpi/\mpi\simeq3.2$ and $\TRH\simeq\mpi$, and at $\TRH\geq10\,\mpi$ it is still $14.7$. The reactions among the dark pions matter little here and raise $\ln A$ by at most one e-fold. The axial vector has the mildest exponents among the derivative portals, but this does not help. What matters is the sign of $n_g$.

\section{Comparison}
\label{sec:comparison}

\begin{table}[t]
  \centering\small
  \renewcommand{\arraystretch}{1.2}
  \begin{tabular}{@{}l@{\hskip 14pt}c@{\hskip 14pt}c@{\hskip 14pt}c@{\hskip 14pt}c@{}}
    \toprule
     & largest & \multicolumn{3}{c}{largest $\ln A$ in scope} \\
    \cmidrule(l){3-5}
    portal and SM coupling & $\TRH/\LD$ & $S\leq0.1$ & $S\leq1$ & any $S$ \\
    \midrule
    noncompact pseudoscalar, electron Yukawa & $1/15$ & $17.0^{+0.1}_{-0.2}$ & $17.4^{+0.2}_{-0.3}$ & $20.0^{+0.6}_{-0.9}$ \\
    noncompact pseudoscalar, photon & $1/15$ & -- & $17.7^{+0.3}_{-0.5}$ & $19.5^{+0.6}_{-0.8}$ \\
    noncompact pseudoscalar, Higgs portal only & $1/15$ & $2.4$ & $2.6$ & $4.2^{+0.2}_{-0.3}$ \\
    CP-even scalar, $\thd\neq0$ & $1/10$ & $1.9$ & $4.3$ & $13.0^{+0.8}_{-0.8}$ \\
    ALP, mass phase, electron & $1/14$ & $2.7$ & $5.5$ & $13.2^{+0.7}_{-0.7}$ \\
    ALP, mass phase, photon & $1/14$ & $1.7$ & $4.5$ & $12.5^{+0.7}_{-0.8}$ \\
    vector, dark flavor charge, $\thd\neq0$ & $1/16$ & $0.9$ & $4.0$ & $12.7^{+0.3}_{-0.3}$ \\
    \midrule
    ALP, gluon-coupled & $1/36$ & $0.5$ & $2.5^{+0.1}_{-0.0}$ & $11.5^{+0.5}_{-0.5}$ \\
    axial vector & $1/20$ & $0.1$ & $1.0$ & $15.9^{+0.9}_{-0.9}$ \\
    vector, dark flavor charge & $1/16$ & $0.05$ & $0.4$ & $4.0^{+0.9}_{-0.6}$ \\
    vector, dark baryon number & $1/28$ & $0.1$ & $1.0^{+0.1}_{-0.1}$ & $15.0^{+0.9}_{-0.8}$ \\
    \bottomrule
  \end{tabular}
  \caption{Largest amplification among the solutions in the scope of \cref{sec:scope}, without and with a bound on the sensitivity to the reheat temperature. The second column is the limit on the reheat temperature, which keeps the error of $\ln A$ from the higher chiral orders below one. The errors quoted are this error for the solution behind the entry. For the noncompact pseudoscalar they include the uncertainty of the low-energy constants in $\zeta$, but not that of the mediator abundance near the Higgs resonance (\cref{sec:pyk}). The latter can change the three entries for the Higgs portal by more than one e-fold. Where none is given the error is below $0.05$. The portals in the lower group are taken at $\thd=0$. For the axial vector and the vector coupled to dark baryon number the entries at bounded $S$ equal the bound within the resolution of the scan, $\ln A\leq S$. For the scalar, the ALPs and the spin-1 portals the last column is set by the limit on $\TRH/\LD$. It is reached at the smallest hierarchies in scope, with $\TRH=\mpi$.}
  \label{tab:summary}
\end{table}

\Cref{fig:headline,tab:summary} collect the results. The division anticipated by power counting is sharp. At $\thd=0$ the solutions of the three spin-1 portals are confined to the region $\ln A\leq S$, and so are those of the gluon-coupled ALP once $\ln A$ exceeds eight. Below a few e-folds the splitting of dark pions, which is less sensitive to $\TRH$ than the growth, moves the gluon-coupled ALP somewhat above this line. Amplification by a factor $e^{10}$ comes with a relic density that changes by at least $e^{10}$ when the reheat temperature is lowered by one e-fold. In these portals the growth does not remove the sensitivity of ultraviolet freeze-in. It adds an exponential one. Their entries in the last column of \cref{tab:summary} carry little significance of their own. With a growth exponent that rises as a power of $\TRH$ the amplification increases with the reheat temperature, and the entries record the largest $\TRH/\LD$ that the scope admits.

The mass-spurion portals populate the region above the line $S=\ln A$, to an extent set by the seed-to-growth ratio and by the seed exponent. The noncompact pseudoscalar, with $\zeta\sim0.1$, fills it up to $\ln A\simeq17$ at sensitivities below $0.1$, $16$ below $0.03$ and $11$ below $0.01$. The scalar with a dark vacuum angle has $\zeta\sim G^2$ and a deeply infrared seed. It reaches thirteen e-folds overall and about two at $S\leq0.1$. The vector with a dark vacuum angle has a ratio of the same size and somewhat less amplification. The mass-phase ALP has $\zeta=\fpi^2/\mpi^2$ and occupies only a wedge in which $\ln A$ falls as $S$ decreases.

\begin{figure}[t]
  \centering
  \includegraphics[width=0.92\textwidth]{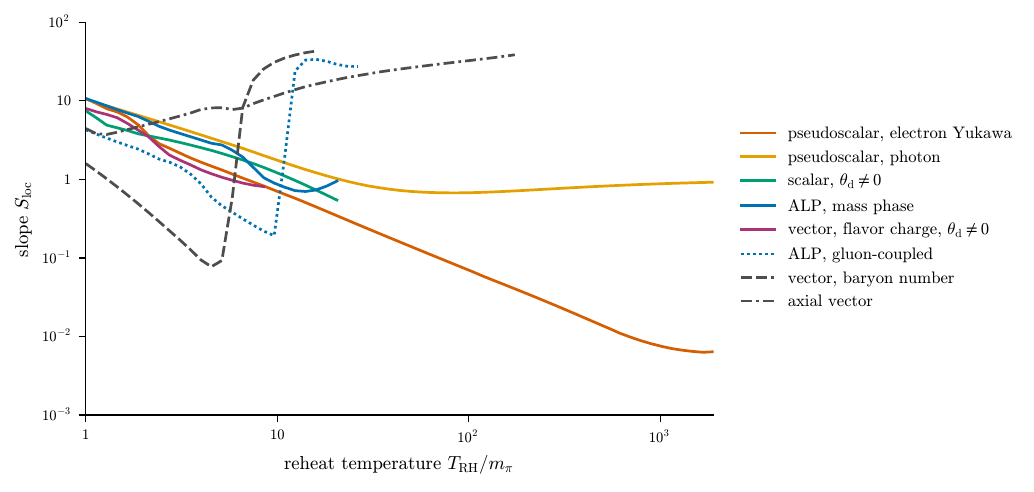}
  \caption{Slope $\Sloc$ as a function of the reheat temperature for one solution of each portal, with the couplings fixed by the relic condition at each $\TRH$. The solution shown is the one with the smallest sensitivity among those in scope with $4\leq\ln A\leq6$, at $\TRH=30\,\mpi$ for the two noncompact pseudoscalars and at $16\,\mpi$ for the others, where the limit on $\TRH/\LD$ leaves less room. The vector coupled to a dark flavor charge has no such solution at $\thd=0$. With a dark vacuum angle it has none at $16\,\mpi$, and it is shown for the solution with the smallest sensitivity at $8.5\,\mpi$. Each curve is drawn only at reheat temperatures where its solution is in scope. The curve of the vector with a dark vacuum angle ends where this vector leaves equilibrium. The other curves, apart from those of the noncompact pseudoscalars, end at the limit on $\TRH/\LD$. Solid lines are mass-spurion portals and broken lines portals with derivative growth. Three features have simple origins. The minima of the vector coupled to dark baryon number, near $5\,\mpi$, and of the gluon-coupled ALP, near $10\,\mpi$, belong to the range in which an infrared seed dominates and the derivative growth does not yet act. The steep rise that follows marks the reheat temperature above which it does. The rise of the mass-phase ALP at the end of its range is due to the splitting of dark pions and to the order-$p^4$ seed. The curve of the photon-coupled pseudoscalar shows no trace of the electroweak crossover, because the solution selected has $\mpi=316$~GeV and lies above it at every reheat temperature.}
  \label{fig:slopes}
\end{figure}

\Cref{fig:slopes} shows why. It follows the slope as a function of $\TRH$ for one solution per portal with an amplification of four to six e-folds. The mass-spurion curves fall with $\TRH$. For the noncompact pseudoscalar with a Yukawa coupling the fall is close to $1/\TRH$, as in \cref{eq:slope}, and it continues for almost three decades, until $\TRH$ approaches the electroweak crossover. The scalar falls as well, more slowly than its seed exponent $n_s=-3$ would suggest, because the splitting of dark pions adds to the slope. The mass-phase ALP falls until about $14\,\mpi$ and then rises as splitting and the order-$p^4$ seed set in. The photon-coupled pseudoscalar falls to about $0.7$ near $80\,\mpi$ and then rises slowly towards $\Sloc=1$, the exponent of its ultraviolet seed. The derivative portals do the opposite. For the axial vector the slope rises with $\TRH$ from about $2\,\mpi$ on. For the vector coupled to dark baryon number and the gluon-coupled ALP it falls only while the reheat temperature is too low for the growth to act, and it jumps by orders of magnitude once it does, as \cref{eq:slopeuv} requires.

The entries of \cref{tab:summary} depend on the criterion of equilibrium, which uses leading-order rates and enters as a threshold. Requiring a thermalization rate of ten times the Hubble rate at every temperature between $\mpi$ and $\TRH$, in place of once, lowers the entries of the electron-Yukawa pseudoscalar by less than one e-fold. Its largest amplification at $S\leq0.1$ lies at the edge of equilibrium. The photon-coupled pseudoscalar at $S\leq1$ is the exception. It loses half an e-fold at three times the Hubble rate and about nine at ten times. The vector with a dark vacuum angle at $S\leq1$ also lies close to the edge of equilibrium and loses $0.3$ at three times the Hubble rate and one e-fold at ten times. The other entries change by less than $0.1$.

The treatment of the reactions among the dark pions is less certain than that of the growth. Their amplitudes are of leading order, and above $\LD$ the cross sections are held constant. Multiplying the rates of $2\dpi\to3\dpi$ and $2\dpi\to4\dpi$ by three, or dividing them by three, changes the entries of the scalar, the ALPs and the spin-1 portals by at most $0.3$. The exception is the electron-coupled ALP at $S\leq1$, which falls by $0.6$ at the higher rates because its best solutions then lie inside a beam-dump limit. The dependence is weak because the splitting stops where the reaction rate, which falls steeply with temperature, drops below the Hubble rate. The higher chiral orders are covered by the errors in \cref{tab:summary}. The spacing of the scan in $\fpi/\mpi$, a factor of $1.8$, matters as well. I have therefore rescanned the neighborhood of the largest values in steps of $1.16$ in $\fpi/\mpi$, which raises the largest amplification of the vector coupled to a dark flavor charge from $2.6$ to $4.0$ and the other entries by at most $0.5$. The entries of \cref{tab:summary} include these points.

Two inputs deserve a further comment. The results are for $N_f=3$, and for $N_f=4$ in the case of the axial vector. The kernels depend on $N_f$ only through the growth coupling times a group factor and through the number of dark pions. Where one seed dominates, the solutions for another $N_f$ are therefore those for $N_f=3$ at a seed coupling larger by $\sqrt{(N_f^2-1)/8}$. Where seeds compete, $\ln A$ departs from this by up to $0.5$ for $N_f=4$ and $0.8$ for $N_f=6$. The limits, the equilibrium of the mediator and the bound on $\TRH/\LD$ do not follow this rescaling, so I have rerun the scan lines that carry the entries of \cref{tab:summary} for other values of $N_f$ (\cref{app:numerics}). \Cref{tab:nf} lists the changes.

\begin{table}[t]
  \centering\small
  \renewcommand{\arraystretch}{1.2}
  \begin{tabular}{@{}l@{\hskip 16pt}cccc@{\hskip 18pt}cccc@{}}
    \toprule
     & \multicolumn{4}{c@{\hskip 18pt}}{$S\leq1$} & \multicolumn{4}{c}{any $S$} \\
    \cmidrule(r{16pt}){2-5}\cmidrule{6-9}
    portal and SM coupling \hfill $N_f=$ & $2$ & $3$ & $4$ & $6$ & $2$ & $3$ & $4$ & $6$ \\
    \midrule
    noncompact pseudoscalar, electron Yukawa &  & ref. & $-0.6$ & $-1.3$ &  & ref. & $-0.6$ & $-1.4$ \\
    noncompact pseudoscalar, photon &  & ref. & $-0.6$ & $-1.3$ &  & ref. & $-0.6$ & $-1.4$ \\
    noncompact pseudoscalar, Higgs portal only &  & ref. & $-0.4$ & $-1.0$ &  & ref. & $-0.5$ & $-1.1$ \\
    CP-even scalar, $\thd\neq0$ &  & ref. & $-1.2$ & $-1.8$ &  & ref. & $-1.7$ & $-3.9$ \\
    ALP, mass phase, electron &  & ref. & $-0.5$ & $-0.9$ &  & ref. & $-0.4$ & $-1.1$ \\
    ALP, mass phase, photon &  & ref. & $-0.2$ & $-0.3$ &  & ref. & $-0.6$ & $-0.8$ \\
    vector, dark flavor charge, $\thd\neq0$ &  & ref. & $-0.8$ & $-1.7$ &  & ref. & $-1.9$ & $-4.3$ \\
    \midrule
    ALP, gluon-coupled &  & ref. & $+0.3$ & $+0.2$ &  & ref. & $-0.7$ & $-1.7$ \\
    axial vector & $0.0$ & $0.0$ & ref. &  & $+1.1$ & $+0.3$ & ref. &  \\
    vector, dark baryon number & $-0.1$ & ref. & $0.0$ & $0.0$ & $+0.8$ & ref. & $-0.6$ & $-1.3$ \\
    \bottomrule
  \end{tabular}
  \caption{Change of the largest $\ln A$ in scope with the number of dark flavors $N_f$, on the scan lines that carry the entries of \cref{tab:summary}. The changes are relative to the $N_f$ used in \cref{tab:summary}, marked ``ref.'', which is $4$ for the axial vector and $3$ for all other portals. Empty fields were not computed.}
  \label{tab:nf}
\end{table}

More dark flavors reduce the amplification of most portals. Between $N_f=3$ and $4$ the loss is below one e-fold except for the two portals that need a dark vacuum angle. The scalar and the vector lose amplification because their $G$ grows as $\tan(\thd/N_f)$ falls. The noncompact pseudoscalar loses some because the loop that generates $\zeta$ grows with $N_f$, by a factor of about three between $N_f=3$ and $6$. At $S\leq0.1$ no entry changes by more than $1.4$. For the vector coupled to a dark flavor charge at $\thd=0$, which is not in the table, an estimate with the linear equation also gives a smaller amplification at larger $N_f$.

One entry is fragile. The most amplified solutions of the photon-coupled pseudoscalar with $S\leq1$ have a sensitivity just below one, the exponent of their ultraviolet seed, and a thermalization rate only about twice the Hubble rate. This is why the entry collapses under a much stricter criterion of equilibrium. Without a bound on $S$ the amplification of this portal is as stable as that of the Yukawa coupling.

The second input is the set of low-energy constants, whose dark-sector values are taken equal to those of QCD. They enter the ratio $\zeta$ of the noncompact pseudoscalar, the order-$p^4$ seed of the ALP and the four-derivative terms. The ratio $\zeta$ matters the most. The uncertainty of its constants is part of the errors in \cref{tab:summary}. It is a fraction of an e-fold at $S\leq0.1$ and grows to just below one e-fold without a bound on $S$, where the hierarchy and $\zeta$ are smallest. The change is smaller than the two e-folds per e-fold of $\zeta$ of \cref{eq:zeta_estimate} where the seed of the SM coupling contributes as well. Varying the coefficient $k$ of the order-$p^4$ seed of the ALP between $0.06$ and $0.44$ around its value of $0.25$ changes the entries of the mass-phase ALPs by less than $0.1$. The four-derivative terms of the gluon-coupled ALP are discussed in \cref{sec:alp}. The choice of the electroweak field strength to which the photon-coupled mediators couple above the crossover, hypercharge or $SU(2)_L$, changes their entries by about $0.2$ at most.

\section{Discussion}
\label{sec:discussion}

\subsection{The origin of a noncompact pseudoscalar}\label{sec:uv}
The most favorable portal is also the least protected one, since nothing keeps a pseudoscalar without a shift symmetry light. It is worth asking what kind of theory could supply it. The remarks that follow are qualitative.

The first observation is that \cref{eq:pyk} is renormalizable as it stands. The dark quarks are vector-like under the dark gauge group and can have a bare mass, and a real pseudoscalar can have a Yukawa coupling $y_{\rm d}=m_q/(N_f\Lambda_a)$ to them. In terms of the growth coupling $y_{\rm d}=\lambda_3\fpi/(2B)$, which is smaller than $\lambda_3$ by more than an order of magnitude. On the amplified solutions of \cref{sec:pyk} the growth coupling lies between $10^{-8}$ and a few times $10^{-6}$, so $y_{\rm d}$ is minute. The dark-quark loop then corrects the mass by $\delta m_a^2\sim N_cN_f\,y_{\rm d}^2\Lambda_{\rm UV}^2/4\pi^2$, which stays below a GeV for cutoffs up to roughly $10^{8}$~GeV. The SM coupling is more demanding. Below the electroweak crossover it is a Yukawa coupling, but above it the coupling is the operator $a\,\bar LHe_R/M$ of dimension five, with $y_e=v/(\sqrt2M)$. The value $y_e\simeq2\times10^{-7}$, where the largest amplification at $S\leq0.1$ is found, corresponds to $M\simeq10^9$~GeV. The leading correction then arises at two loops, $\delta m_a^2\sim\Lambda_{\rm UV}^4/[(16\pi^2)^2M^2]$. Keeping it below a GeV requires $\Lambda_{\rm UV}\lesssim4\times10^5$~GeV, and $\Lambda_{\rm UV}\lesssim3\times10^4$~GeV for $y_e\simeq3\times10^{-5}$, the upper end of the target range of \cref{sec:prospects}. These are estimates of the order of magnitude, and a sub-GeV mediator tightens them somewhat. The lightness of the mediator is therefore natural only if the SM coupling is resolved by new physics far below the scale $M$ that suppresses it. Without such physics the mass is tuned, and in either case it lacks an explanation.

The second observation is a constraint on such an explanation. The obvious way to obtain a pseudoscalar with a coupling proportional to the dark-quark mass is to let the mass arise from the expectation value $v$ of a complex field $\Phi=(v+h+ia)/\sqrt2$ with a Yukawa coupling to the dark quarks. The coupling of $a$ is then exactly linear at tree level, as in \cref{eq:pyk} with $N_f\Lambda_a=v$. The CP-even partner $h$ couples to pairs of dark pions as in \cref{eq:scalar_pair} and to $a^2$ through the potential, however, and its exchange generates the seed $aa\to\dpi\dpi$. If $h$ is heavy, integrating it out gives a contact term with $\lambda_2=\mpi^2/v^2$, whatever the mass of $a$. This is the compact value $\zeta=\fpi^2/\mpi^2$. The heavy radial mode enforces the nonlinear realization, and $a$ is an ALP again. If $h$ is as light as $a$, the contact term is suppressed, but $h$ is then a second mediator with its own pair seed of the size found in \cref{sec:theta}. A small $\zeta$ thus requires that $a$ is not the partner of the field that gives the dark quarks their mass. The dark-quark mass must be dominantly a bare mass, with $a$ a spectator that has a small Yukawa coupling.

A third requirement is that the coupling is CP-conserving. A scalar admixture $\tan\beta$ in the coupling of $a$ reintroduces a pair seed through dark-pion exchange, in proportion to $\tan^2\beta$, and a dark vacuum angle has the same effect. For the vacuum angle the size can be estimated. With $\thd\neq0$ the mass source $2Bm_qe^{i\thd/N_f}[1+ia/(N_f\Lambda_a)]$ contains a vertex $a\dpi\dpi$ with coupling $\lambda_3\fpi\tan(\thd/N_f)$, and dark-pion exchange gives a pair seed with
\begin{equation}
  \zeta_\theta\sim\left(\frac{\fpi}{\mpi}\right)^2\tan^2\frac{\thd}{N_f} ,
\end{equation}
the inverse of the relation for the scalar of \cref{sec:theta}, up to a factor of order one that depends on $m_a/\mpi$ in the same way. It stays below the loop-level value of \cref{eq:zetaeff} for $\tan(\thd/N_f)\lesssim\sqrt{\zeta}\,\mpi/\fpi$. The condition $\TRH\leq\LD/15$ bounds the hierarchy from below, $\fpi/\mpi\geq2.1\,\TRH/\mpi$ for $N_f=3$. The solutions with $\ln A\simeq17$ at $S\leq0.1$ have $\TRH\gtrsim0.9\times10^3\,\mpi$ and therefore need $\thd$ below about $7\times10^{-4}$, and those with $\ln A\simeq13$ at $\TRH\simeq200\,\mpi$ need $\thd$ below about $3\times10^{-3}$. The most favorable portal thus needs a dark analog of the strong CP problem to be solved at the level of $10^{-3}$, and a pseudoscalar without a shift symmetry cannot relax the angle dynamically. This is also where the hierarchy, otherwise nearly redundant, matters. A smaller hierarchy relaxes the bound on $\thd$, but it lowers $\LD$ and with it the reheat temperatures allowed. A complete model would have to explain the light mass, the absence of a partner and the approximate CP symmetry together, and I leave its construction to future work.

\subsection{Prospects for discovery}\label{sec:prospects}
Because the mediator is required to be thermal, each favorable portal comes with a target for laboratory searches that is bounded on both sides. The SM coupling cannot be smaller than the value that maintains equilibrium between $\mpi$ and $\TRH$, and it cannot be much larger without opening a seed that overwhelms the growth. The colored regions of \cref{fig:master_ps,fig:master_scalar,fig:master_vtheta} are these targets.

For the noncompact pseudoscalar with an electron coupling, amplification by more than ten e-folds occurs for $y_e$ between $1.3\times10^{-9}$ and $3\times10^{-5}$ and mediator masses between $19$~MeV and about $50$~GeV. At $S\leq0.1$ it requires $y_e\geq1.8\times10^{-7}$ and $m_a\lesssim1.1$~GeV, and more than fifteen e-folds at $S\leq0.1$ occur for $y_e$ between $1.8\times10^{-7}$ and $1.2\times10^{-6}$ and $m_a$ between $0.07$ and $1.1$~GeV. The mediator decays to $e^+e^-$, promptly at the upper end of this range and with a macroscopic decay length at the lower end. The upper part of the range is the domain of searches for lepton-coupled pseudoscalars at $e^+e^-$ colliders and in decays of SM mesons \cite{Altmannshofer:2022ckw}, and the lower part that of beam dumps with a long decay volume, including proposed facilities such as SHiP \cite{alekhin_facility_2016}. Current limits already remove the lightest mediators over much of the coupling range, as the top row of \cref{fig:master_ps} shows.

For the scalar with a dark vacuum angle, the amplification exceeds three e-folds for mixing angles between $9\times10^{-7}$ and $7\times10^{-4}$ and scalar masses between $0.2$ and about $40$~GeV, and at $S\leq1$ it is largest for masses between $0.2$ and $0.6$~GeV. This is the standard benchmark of searches for long-lived scalars in kaon and $B$-meson decays and at beam dumps \cite{Winkler:2018qyg,alekhin_facility_2016}. The amplified region of \cref{fig:master_scalar} lies directly below the current limits from rare kaon and $B$-meson decays, so improvements of these searches probe it from above. For the vector with a dark vacuum angle (\cref{fig:master_vtheta}) the most amplified solutions have masses between $0.1$ and $0.7$~GeV and $\varepsilon$ between $1.5\times10^{-8}$ and $10^{-7}$. They lie just below the reach of past beam dumps. The central projections of SHiP for dark photons with visible decays \cite{SHiP:2020vbd,Climescu:2026ship} cover every solution of the scan with $\ln A>10$, the smallest mixings by a margin below the uncertainty of the projection, and at $S\leq1$ every solution with $\ln A>3$. Less amplified solutions extend to larger mixings and heavier vectors, beyond this reach.

A discovery of the mediator would not by itself establish the mechanism. It would fix the SM coupling and the mediator mass, and with them the seed that the SM coupling opens and the thermal history of the mediator. The relic density would then determine the growth coupling up to the dependence on $\TRH$, which for these portals is weak. The dark pions themselves couple to the SM only through the mediator and with the small growth coupling, and I do not expect signals in direct or indirect detection. Semi-annihilation $\dpi\dpi\to\dpi\phi$ followed by the decay of the mediator would inject energy today, but its cross section is proportional to $\lambda_3^2$ and lies orders of magnitude below the limit from the cosmic microwave background \cite{Planck:2018vyg}. Their self-interactions are those of their chiral Lagrangian. The limit from galaxy clusters removes only solutions with light dark pions at the smallest hierarchies (\cref{app:limits}). For the noncompact pseudoscalar the relic density leaves $\fpi/\mpi$ free, and the large values that its insensitive solutions require make the self-interactions negligible.

\section{Conclusions}
\label{sec:conclusions}

Dark pions with a mediator to the Standard Model contain the ingredients of \mechname{} without further model building. They have a seed, and they have a vertex through which a dark pion converts a mediator into a second dark pion. I have asked which mediators realize the mechanism in the sense that matters for predictivity, namely a relic density that is exponentially amplified by the growth and yet insensitive to the reheat temperature. The answer consists of a classification and of scans of every portal whose growth vertex is calculable.

The classification rests on one observation. The growth rate per Hubble time scales as $T^{2d_g-9}$ with the dimension $d_g$ of the growth vertex. A vertex with derivatives makes the growth an ultraviolet process, which acts on the dark pions present at reheating and leads to $S\gtrsim\ln A$. The exponential sensitivity to a coupling is then traded for an exponential sensitivity to the initial condition. In a dark sector without a vacuum angle this is the case for every spin-1 mediator, whether it couples to dark baryon number, to a dark flavor charge or to an axial current of the dark quarks. It is also the case, once the amplification exceeds a few e-folds, for an ALP coupled to the dark gluons, whose four-derivative interactions overtake the leading ones at temperatures of a few dark-pion masses. An amplitude that does not rise with energy must be proportional to the dark-quark mass. The growth is then an infrared process at $T\sim\mpi$, and the relic density forgets the reheat temperature as $\mpi/\TRH$ or faster.

Among the mass-spurion portals the quality of the realization is set by the ratio $\zeta$ of the seed coupling to the squared growth coupling. A pseudoscalar that is not a Goldstone boson has $\zeta\simeq0.1$, generated at one loop, and realizes the mechanism best. With an electron Yukawa coupling, a thermal mediator allowed by current limits and a reheat temperature below the electroweak scale, it amplifies the relic density by up to seventeen e-folds at $S\leq0.1$, a value set by the size of $\zeta$ and by the lightest dark pions that equilibrium up to $\TRH$ and the limits from beam dumps allow. It requires a small dark vacuum angle, $\thd\lesssim10^{-3}$, since the angle reintroduces a pair seed that grows with the hierarchy. A CP-even scalar and a vector coupled to a dark flavor charge belong to this class if and only if the dark sector has a vacuum angle. The scalar reaches about two e-folds at the same sensitivity and the vector less than one. For an ALP that is the phase of the dark-quark mass, periodicity fixes $\zeta=\fpi^2/\mpi^2$. The demands of growth and of insensitivity on the hierarchy $\fpi/\mpi$ then conflict, and the ALP reaches two to three e-folds. The dark pions of these portals also react with one another. The splitting $2\dpi\to3\dpi$ adds to the amplification at a small hierarchy, and it makes the relic density more sensitive to the reheat temperature, since dark pions made earlier are energetic enough to split. The noncompact pseudoscalar avoids this, because its hierarchy can be large.

Insensitivity to the reheat temperature is not insensitivity to every initial condition. Whatever the dark sector contains at reheating is amplified by the same exponential factor as the seed. For seventeen e-folds this requires a branching ratio of the inflaton into the dark sector below a few times $10^{-6}$ for GeV-scale dark pions.

Several directions lie outside the scope adopted here. They include a mediator that is not in equilibrium with the Standard Model at every temperature between $\mpi$ and $\TRH$, a dark bath at its own temperature, reheat temperatures closer to the dark confinement scale, where the higher chiral orders matter, non-degenerate dark quarks, and dark matter shared between dark pions and dark baryons. Within the scope, the two tasks that the results single out are a model for the noncompact pseudoscalar along the lines of \cref{sec:uv} and a dedicated study of the reach of current and planned searches in the target regions of \cref{sec:prospects}.

\acknowledgments
I thank Hitoshi Murayama and Nud\v{z}eim Selimovi\'c for helpful discussions in the early stages of the project. I thank Clara Xu for helpful comments on the manuscript. This research used the Savio computational cluster resource provided by the Berkeley Research Computing program at the University of California, Berkeley. B.N. is supported by the NSF grant PHY-2515115 and the UC Dissertation-Year Fellowship. Parts of this work were prepared with the assistance of the AI system Claude under the author's direction; all results were checked against the scan outputs, and the author takes full responsibility for the content.

\appendix
\section{Numerical method}
\label{app:numerics}

Without reactions among the dark pions their phase-space density obeys the linear equation
\begin{equation}
  \left(\partial_t - H p\,\partial_p\right) f_\dpi(p) = \lambda_3^2 D \left[ \int\! \frac{d^3p'}{(2\pi)^3}\, \mathcal K(p,p';T)\, f_\dpi(p') - \Gamma(p;T)\, f_\dpi(p)\right]
  + \sum_i \xi_i\, \mathcal{S}_i(p;T),
  \label{eq:app-boltz}
\end{equation}
where the bracket describes $\dpi\phi\to\dpi\dpi$ on a mediator bath with a Bose--Einstein distribution, $D$ is the dark-flavor factor of the portal, and $\mathcal{S}_i$ are the seed spectra with coefficients $\xi_i$ fixed by the couplings. All squared matrix elements are linear combinations of a small set of classes. These are a constant, a constant plus dark-pion poles as in \cref{eq:theta_growth}, the WZW structure $\tfrac14[stu-\mpi^2(\mpi^2-m_\phi^2)^2]$, the four-derivative structure of \cref{eq:L4} and the axial contact term. For each class and mediator mass the gain kernel $\mathcal K$ and the loss rate $\Gamma$ are tabulated on $257$ temperatures and $128$ momenta, a resolution at which refining the tables changes the yields by less than a percent for all classes except the four-derivative one (see below).

The equation is solved in comoving momentum. Because it is linear, one solution of the adjoint equation, integrated backwards from late times, gives the response $w$ of \cref{eq:linear} and hence the yield for every reheat temperature at once. A family of adjoint solutions in $\ln\lambda_3^2$ and interpolation give the relic coupling on a logarithmic grid of $61$ reheat temperatures between $\mpi$ and $1.9\times10^3\,\mpi$, about eighteen per decade. The upper end of the grid is a choice. Three decades are enough to display the asymptotic behavior of every slope, and the limits on $\TRH/\LD$ cut the range off earlier for all portals except the noncompact pseudoscalar. The number-density equation uses the same kernels with a thermal dark-pion distribution. For the vector coupled to a dark flavor charge the number-density equations are solved for each dark-flavor class, with the seeds, the growth matrix, elastic flavor conversion and the anomalous decay of the neutral dark pion. They establish that the conversion is fast on the amplified solutions, and the full equations below then use the flavor-averaged growth rate.

\Cref{tab:scans} lists the scan ranges, almost $3\times10^6$ model points in all. Each cell of the parameter-space figures, in mediator mass and coupling, takes the largest amplification of the solutions in scope in it. The scan lines (all parameters fixed except the coupling) that attain these maxima are rescanned at sixteen values per decade, and the cells are evaluated on the coarse grid and on the refined lines separately, then interpolated between cell centers for display and combined. In the panels with a bound on $S$, $\ln A$ is interpolated between neighboring reheat temperatures to the point where $S$ reaches the bound. For the axial vector at $S\leq1$ the amplification comes from $\fpi/\mpi\geq10^3$, where the scan is coarser, and the colors also use cells as wide as this spacing. On the refined lines $\ln A$ changes by less than $0.3$ between neighboring values in $99\%$ of the steps, and the refined points reproduce the coarse ones where the two coincide.

Every range was extended until no solution in scope lies on its edge, or until it reached an end of one of three kinds. The first kind is set by physics or by the scope. A reheat temperature that satisfies both $\TRH\geq\mpi$ and the limit on $\TRH/\LD$ exists only above a smallest $\fpi/\mpi$, which lies between $1.4$ for the scalar and $5$ for the gluon-coupled ALP. The scans start below it, and the largest amplifications of the scalar, the ALPs and the spin-1 portals lie next to this end (\cref{tab:summary}). At $\thd=\pi$ degenerate dark quarks are in Dashen's phase, the mixing angle and the kinetic mixing end at one, and the Yukawa coupling ends below its perturbative bound $\sqrt{4\pi}$, with no solution in scope there. The second kind is a choice. At $\mpi=316$~GeV the mediators reach about a TeV, where the compilation of limits of \cref{app:limits} ends, and the solutions in scope there lie far below the largest amplifications. The upper end of the reheat temperature is discussed above. For the pseudoscalars, continuing it with the number-density solution stored with the scans gives no larger value in scope, while for the derivative portals $\ln A$ keeps rising with the reheat temperature (\cref{sec:comparison}). The third kind are ends where the amplification fades. At the largest $\fpi/\mpi$, and at the largest $c_f$ of the electron ALP, $\ln A$ falls steadily towards the edge, because the growth vertices are suppressed by powers of $1/\fpi$ or the coupling to the dark sector becomes too weak. For most portals only unamplified solutions remain there, where freeze-in becomes ordinary. For the vectors coupled to dark baryon number and to the axial current and for the gluon-coupled ALP, $\ln A$ at the edge is well below the largest amplification, and no cell of \cref{fig:master_alp,fig:master_vecB,fig:master_axial} holds solutions only at that end.

\begin{table}[t]
  \centering\small
  \renewcommand{\arraystretch}{1.2}
  \begin{tabular}{@{}l@{\hskip 12pt}c@{\hskip 12pt}c@{\hskip 12pt}c@{\hskip 12pt}l@{}}
    \toprule
    portal & $\mpi$ [GeV] & $m_\phi/\mpi$ & $\fpi/\mpi$ & SM coupling \\
    \midrule
    pseudoscalar, Yukawa & $0.003$--$316$ & A & -- & $y_e$: $10^{-12}$--$3.16$ \\
    pseudoscalar, photon & $0.01$--$316$ & A & -- & $\gag$: $10^{-12}$--$10^{-2}~{\rm GeV}^{-1}$ \\
    pseudoscalar, Higgs portal & $0.01$--$316$ & A & -- & $\lah$: $10^{-10}$--$1$ \\
    ALP, photon & $0.01$--$316$ & B & $0.55$--$10^4$ & $\gag$: $10^{-10}$--$10^{-2}~{\rm GeV}^{-1}$ \\
    ALP, electron & $0.002$--$316$ & B & $0.55$--$10^4$ & $c_f$: $10^{-2}$--$10^{10}$ \\
    ALP, gluon & $0.01$--$316$ & B & $0.55$--$3.3\times10^4$ & $\gag$: $10^{-10}$--$10^{-2}~{\rm GeV}^{-1}$ \\
    CP-even scalar & $0.03$--$316$ & C & $0.55$--$10^4$ & $\sin\vartheta$: $10^{-9}$--$1$ \\
    vector, dark baryon number & $0.003$--$316$ & D & $0.55$--$10^5$ & $\varepsilon$: $10^{-12}$--$1$ \\
    vector, dark flavor charge & $0.01$--$316$ & D & $0.55$--$10^4$ & $\varepsilon$: $10^{-12}$--$1$ \\
    vector, dark flavor charge, $\thd\neq0$ & $0.01$--$316$ & E & $2.2$--$10^4$ & $\varepsilon$: $10^{-9}$--$1$ \\
    axial vector & $0.003$--$316$ & D & $0.64$--$10^4$ & $\varepsilon$: $10^{-9}$--$1$ \\
    \bottomrule
  \end{tabular}
  \caption{Scan ranges. Mass ratios: A, twenty values between $0.1$ and $6$, dense near the thresholds at $1$, $2$ and $3$; B, eleven values between $0.1$ and $3.5$; C, $0.5$, $1$, $1.5$, $2.5$ and $4.5$; D, $0.3$, $1$, $2$, $2.9$ and $3.5$; E, $0.3$, $0.5$, $1$, $1.5$, $1.9$, $2.5$ and $2.9$. The hierarchy $\fpi/\mpi$ does not enter for the noncompact pseudoscalar. The scalar and the vector at $\thd\neq0$ are also scanned in $\thd$ from $\pi/2$ to $0.999\pi$. The SM coupling is scanned at two or four values per decade, and the reheat temperature on $61$ values between $\mpi$ and $1.9\times10^3\,\mpi$.}
  \label{tab:scans}
\end{table}

The scans of the noncompact pseudoscalar were run at a constant $\zeta=0.13$ and then converted to the value of $\zeta$ that belongs to each reheat temperature. The sensitivity compares the yields at $\TRH$ and $\TRH/e$ at the same $\zeta$, that of $\TRH$. Because the equation is linear, the yield is $\zeta^2\lambda_3^4\,Y_{aa}+g^2\lambda_3^2\,Y_{\rm SM}$, where $g$ is the SM coupling and the two functions depend on $\lambda_3$, $\TRH$ and the masses. I computed $Y_{aa}$ separately for every pair of masses with amplified solutions in scope, obtained $Y_{\rm SM}$ from the stored solutions and solved the relic condition again. The result agrees with scan lines rerun at $\zeta=0.04$ and $0.4$ to $0.002$ in $\ln A$, and with direct solutions behind the entries of \cref{tab:summary}. For $N_f\neq3$ I use \cref{eq:zetaeff} at that $N_f$ with the same constants. For the gluon-coupled ALP the constants $c_s$ and $c_t$ were kept at their values for $N_f=3$, a simplification of the size of the variation of these constants in \cref{sec:alp}. For four or more flavors a further constant, $L_0$, is independent and is not included.

For the vector with a dark vacuum angle the full equations are solved on the whole grid of \cref{tab:scans}, at every second reheat temperature. The dark-pion mass is scanned at four values per decade, and at eight between $0.03$ and $3$~GeV and, for $m_V/\mpi$ between $0.5$ and $1.9$, up to $316$~GeV. The hierarchy is spaced by a factor of $1.45$ up to $130$ and more widely above, where the amplification is below $0.7$ and falls. Six dark vacuum angles are used, $\thd/\pi=0.5$, $0.75$, $0.9$, $0.97$, $0.99$ and $0.999$. The lines that carry the largest amplification in the cells of \cref{fig:master_vtheta} are rescanned at sixteen values of $\varepsilon$ per decade, and a finer grid in all parameters covers the neighborhood of the entries of \cref{tab:summary}. The growth is averaged over the dark flavors, because elastic scattering converts them faster than the universe expands, by a factor of more than $200$ on the solutions with $\ln A>1$. I checked \cref{eq:growth_vtheta} against an explicit sum over dark flavors and polarizations.

For the noncompact pseudoscalar the variations of $N_f$ and of the inputs in \cref{sec:comparison} rerun, with the same code, all scan lines whose solutions in scope come within $\min(3,\,0.25\ln A_{\max}+0.3)$ e-folds of an entry $\ln A_{\max}$ of \cref{tab:summary}. The best value on the lines that were not rerun plus the largest increase of $\ln A$ seen on those that were stays below the new entry, so no other line can carry it. In the window of the Higgs portal below $m_a=m_h/2$ I solved the equations again on a finer grid in $m_a$, $m_a/\mpi$ and $\lah$, with the share of the mediator in the relic condition. The variations use the mediator mass of the largest amplification, $62.5$~GeV, at four values of $m_a/\mpi$. Rerunning lines without a variation reproduces the stored solutions to $|\Delta\ln A|<2\times10^{-5}$. For the other portals the variations solve the full equations on the $25$ lines with the largest amplification for each bound on $S$, at the hierarchy of the line and at $0.75$ and $1.33$ times this value. The finer scan covers the first five of them, in steps of $1.16$ in $\fpi/\mpi$ and with neighboring values of $\mpi$ and of the SM coupling. It includes the hierarchy at which the limit on $\TRH/\LD$ is reached at $\TRH=\mpi$. The flavor-resolved equations of the vector coupled to a dark flavor charge are written for $N_f=3$. The estimate for other $N_f$ uses flavor-averaged solutions of the linear equation.

An independent Monte Carlo simulation of \cref{eq:app-boltz}, with explicit four-vector amplitudes and bath particles sampled from their distributions, reproduces the yields of the solver within $2$ to $4\%$. This holds for the constant, pole, WZW and axial classes, for pair, fermion and decay seeds, at growth exponents of order one and $\TRH/\mpi$ from $10$ to $1900$. The momentum grid, the time step and the interpolation of the tables change the yields by less than a percent for these classes, and for the axial class at $\ln A=20$ to $31$ the change in $\ln A$ is below $0.01$. The four-derivative class is the least accurate, at the level of ten percent in the response. For growth amplitudes that rise with energy and for hard seeds, the comparison with the Monte Carlo at large growth exponents is limited by the variance of the latter to a few tenths in $\ln Y$. None of these uncertainties is visible on the scale of \cref{fig:headline}.

The two treatments of the linear equation compare as follows. Momentum-resolved and number-density solutions agree at the median for the compact ALP and the scalar. For the noncompact pseudoscalar the momentum-resolved coupling is smaller, because the dark pions are colder than the bath and convert faster. For the derivative portals the momentum-resolved $\ln A$ exceeds the number-density one by about one e-fold, because dark pions produced at high energy convert faster than thermal ones. For the vector with a dark vacuum angle the dark pions are again colder than the bath and convert faster. This raises $\ln A$ by $0.2$ and $0.6$ at the entries of \cref{tab:summary} with $S\leq0.1$ and $S\leq1$. At the entry without a bound on $S$, where $\TRH=\mpi$, the momentum-resolved $\ln A$ is lower by $0.4$.

The thermalization rate of the mediator enters only through the scope condition of \cref{sec:scope}, which requires $\Gamma_\phi(T)>H(T)$ for all $\mpi\leq T\leq\TRH$. For pseudoscalars and ALPs coupled to leptons, $\Gamma_\phi$ includes inverse decays with vacuum masses, Compton-like scattering and pair annihilation with thermal masses, and above the crossover the processes of the gauge-invariant operator $\bar L H e\,a$. For the Higgs-mixed scalar it includes the same processes for Yukawa couplings $\sin\vartheta\, m_f/v(T)$ and, above the crossover, the decays and inverse decays through the trilinear coupling to $|H|^2$. For photon-coupled mediators it is the rate of Primakoff processes, annihilation and coalescence with screening, and for the Higgs-portal pseudoscalar that of pair processes with the Higgs doublet and the gauge bosons, both on the whole range of temperature. For kinetically mixed vectors it falls as $T^{-1}$, so the condition at $\TRH$ suffices. For the axial vector the longitudinal polarization drives the growth and couples to the plasma in its own way, and I require equilibrium for it separately. These are leading-order rates, adequate for a criterion that enters as a threshold.

With the reactions among the dark pions, \cref{eq:app-boltz} acquires the terms
\begin{equation}
  \Gamma_{\rm el}(T')\left[f_{\rm MB}(p;T',n_\dpi)-f_\dpi(p)\right]+\frac{\dot n_{2\to3}+\dot n_{2\to4}}{n_\dpi}\,f_{\rm MB}(p;T',n_\dpi) , \label{eq:app-react}
\end{equation}
where $f_{\rm MB}$ is the Maxwell--Boltzmann distribution with the number density $n_\dpi$ and the mean energy of $f_\dpi$, which define $T'$, and $\dot n_{2\to3}$ and $\dot n_{2\to4}$ are the reaction terms of \cref{eq:reactions}. The first term is a relaxation at the thermal rate $\Gamma_{\rm el}=n_\dpi\langle\sigma v\rangle_{\rm el}$ of elastic scattering at order $p^2$ and conserves number and energy. When $\Gamma_{\rm el}$ exceeds the Hubble rate, the distribution is thermal at $T'$. Dark pions made by $2\dpi\to3\dpi$ and $2\dpi\to4\dpi$ take their energy from the dark pions that are present, so that $T'$ is lowered at each step until the energy density is conserved. The equations are no longer linear in $f_\dpi$. They are integrated forward in time for each reheat temperature and each trial coupling, on the same grids and with the same kernels, and the coupling is adjusted until the relic density agrees with the observed one to $3\times10^{-4}$. With the reactions switched off this reproduces the adjoint solution to $10^{-4}$ in $\ln A$ and $10^{-3}$ in $S$, and halving the time step changes $\ln A$ by at most $0.04$.

The squared amplitudes are summed over final and averaged over initial dark flavors, with $N_c=3$ in \cref{eq:wzw5}. The amplitude of $2\dpi\to4\dpi$ is the tree amplitude of order $p^2$, with the six-pion contact term and the diagrams with one propagator. For the scalar portal and for the vector with a dark vacuum angle I add to $2\dpi\to3\dpi$ the tree amplitude of order $p^2$ at nonzero $\thd$, with its contact term and its one- and two-pole diagrams. The corresponding diagrams of $2\dpi\to4\dpi$ are left out, since they change its cross section by less than $2\%$ above $\sqrt s=9\,\mpi$. I checked the tree amplitudes to be independent of the parametrization of $U$. Above $\sqrt s=\LD$ the chiral amplitudes do not apply, and I hold the cross sections at their values at $\LD$. Every second reheat temperature is solved on scan lines with $\ln A>1$ and every fourth on the others, and the differences from the linear solution, which vary slowly, are interpolated. The interpolation is least accurate for the gluon-coupled ALP where splitting sets in, with deviations in $\ln A$ of up to $0.25$. The solutions behind the entries of \cref{tab:summary} were also solved directly, and they agree with the table to better than $0.02$, except for the unamplified one of the vector coupled to dark baryon number at $S\leq0.1$, where the interpolation is off by $0.05$.

The error estimate of \cref{sec:scope} uses the same equations. The factors $(1+s/\LD^2)^{\pm1}$ multiply the amplitudes inside the integrals over $s$ that give the kernels, the seed spectra and the reaction rates. For the reactions both factors are constant above $\LD$, like the cross sections. The growth coupling is adjusted to the relic density again for each of the eight combinations of signs, at fixed SM coupling. I computed the error in this way on about $330$ solutions with $\TRH$ close to the limits, which cover the hierarchies, mass ratios, couplings and dark-pion masses of the scans, and on those behind the entries of \cref{tab:summary} and the upper edges of the regions in \cref{fig:headline}. For the noncompact pseudoscalar only the latter two were computed, with the linear equation. To them I add the shifts that result from changing $\zeta$ by $-0.02$ and $+0.04$ (\cref{sec:pyk}). The limit of each portal is the largest $\TRH/\LD$, rounded down, at which none of its solutions has an error above one. The largest errors come from heavy mediators with weak SM couplings at $\TRH\simeq\mpi$.

\section{Limits on the mediators and on dark-pion scattering}
\label{app:limits}

Each solution is assigned one of three states, allowed, excluded or without information, by comparing the mass and SM coupling of its mediator with a compilation of limits for the relevant class of mediator. Only allowed solutions are in scope. The grey regions of \cref{fig:master_alp,fig:master_ps,fig:master_scalar,fig:master_vtheta,fig:master_vecB,fig:master_vecT,fig:master_axial} show the compilation by class, as laboratory, astrophysical or cosmological.

For the photon-coupled pseudoscalars the limits are from beam dumps, $e^+e^-$ and hadron colliders, supernovae, stellar cooling and the cosmology of ALP decays \cite{ohare_axionlimits_2020,FASER:2024bbl,BelleII:2026alp,caputo_low-energy_2022,fiorillo_energy_2025,diamond_multimessenger_2024,diamond_axion-sourced_2023,depta_robust_2020,Knapen:2016moh}. For lepton-coupled pseudoscalars they are from beam dumps, colliders, lepton magnetic moments, supernovae and nucleosynthesis \cite{Altmannshofer:2022ckw,Liu:2017htz,Eberhart:2025lyu,Fiorillo:2025sln,sabti_refined_2020}, together with the limits on the loop-induced photon coupling. For the electron coupling I add the beam dumps E141, KEK and Orsay \cite{Riordan:1987aw,Konaka:1986cb,Davier:1989wz}. Their reach for a pseudoscalar follows from the limits on vectors of ref.~\cite{Andreas:2012mt} and the ratio of the event yields for the two spins. For kinetically mixed vectors, visible or invisible according to the dominant decay, I use the compilation of ref.~\cite{ilten_serendipity_2018} extended by later searches \cite{NA482:2015wmo,FASER:2023tle,FASER:2026expanded,NA62:2023qyn,CMS:2023hwl,NA62:2025hadronic,NA64:2023wbi,NA62:2025hidden}, supernova limits \cite{Caputo:2025handbook,Wang:2026supernova}, electroweak precision and high-mass dilepton limits, and a lifetime bound from nucleosynthesis. Above $274$~GeV, where the digitized electroweak-precision limit ends, I continue it as $\varepsilon_{\max}\propto m_V$, since the oblique corrections of a heavy vector fall as $\varepsilon^2m_Z^2/m_V^2$. For the Higgs-mixed scalar the limits are from rare kaon and $B$-meson decays and beam dumps \cite{Winkler:2018qyg,NA62:2021zjw,MicroBooNE:2025scalar,NA62:2025hadronic,NA62:2025hidden}, LEP searches, the Higgs signal strength, the bound on the lifetime from nucleosynthesis \cite{Fradette:2017sdd}, which I take from the compilation of ref.~\cite{Winkler:2018qyg}, and supernova cooling, the low-energy supernova population and the galactic positron flux \cite{Joseph:2026sne,Hardy:2024gwy}. The two most recent calculations of the cooling limit differ by up to two orders of magnitude in the mixing angle above which the scalar is trapped in the core. I exclude the union of the two regions. For the quartic coupling of the scalar (\cref{sec:theta}), the invisible width of the Higgs boson bounds $\Gamma(h\to\varphi\varphi)=\lambda_q^2v^2\beta/(8\pi m_h)$ for $m_\varphi<m_h/2$ by ${\rm BR}<0.107$ \cite{ATLAS:2022vkf}, whatever the scalar decays to. For the pseudoscalar with only a Higgs-portal coupling they are the overabundance of the stable mediator, the invisible width of the Higgs boson \cite{ATLAS:2022vkf} and direct detection \cite{LZ:2024zvo}, applied as described in \cref{sec:pyk}. The abundance is computed from the annihilation through the Higgs boson with its full width and into Higgs pairs. It reproduces the relic coupling of ref.~\cite{Cline:2013gha} within $7\%$ between $50$ and $300$~GeV, except on the edge of the resonance, where the curve is steep. For the vector coupled to a dark flavor charge the late decays of the neutral dark pion are treated as described in \cref{sec:vt}.

Above $1$~GeV the electron coupling is also constrained by Bhabha scattering at LEP~II, for mediator masses up to the TeV range. I recast the combined differential cross sections of $e^+e^-\to e^+e^-$ at $\sqrt s=189$ to $207$~GeV \cite{ALEPH:2013dgf} with tree-level amplitudes for photon, $Z$ and pseudoscalar exchange in the $s$ and $t$ channels, and a $1\%$ normalization uncertainty at each energy. The same fit gives $\Lambda>10.0$ and $10.6$~TeV for the two signs of the LR contact interaction, against $8.5$ and $11.9$~TeV from the LEP combination. It excludes $y_e>0.055$ for $m_a\lesssim50$~GeV, $y_e>0.024$ near the LEP energies and $y_e/m_a>3.4\times10^{-4}~{\rm GeV}^{-1}$ above a TeV, for the weaker of a minimal width and $\Gamma_a=0.1\,m_a$. It removes only solutions without amplification, with $\ln A\leq0.01$.

The dark pions scatter elastically through their chiral Lagrangian. At threshold and for $\thd=0$ the leading order gives, averaged over dark flavors,
\begin{equation}
  \frac{\sigma}{\mpi}\simeq3.5\times10^{-6}\left(\frac{\rm GeV}{\mpi}\right)^{3}\left(\frac{\mpi}{\fpi}\right)^{4}{\rm cm}^2/{\rm g}
\end{equation}
for $N_f=3$, in agreement with ref.~\cite{hochberg_mechanism_2014}, and four percent less for $N_f=4$. For the scalar portal and for the vector with a dark vacuum angle I include the exchange of a dark pion at nonzero $\thd$. I require $\sigma/\mpi<1~{\rm cm}^2/{\rm g}$, the usual reading of observations of galaxy clusters \cite{Randall:2008ppe,Tulin:2017ara}. Within the limits on $\TRH/\LD$ this removes no amplified solution.

The compilation covers mediator masses from far below an eV to a TeV. On the coarse grid of the scans (without the refined coupling lines, which are not a uniform sample), the share of solutions without limit information is below $3\%$ for every portal of \cref{tab:summary} except the Higgs-portal pseudoscalar, for which it is $9\%$. The share of allowed solutions is between $53$ and $63\%$, except for the Higgs-portal pseudoscalar with $25\%$. The limits remove ranges of the SM coupling and of the mediator mass. Except where noted in the text they do not change the region of the plane of $S$ and $\ln A$ that a portal occupies. The compilation combines limits that were derived independently, and between two of them a narrow window in coupling can remain open. Digitized limits are stored on a grid in mass, and close to their edges I count a point as excluded if it is excluded in its own cell of this grid or in a neighboring one. The figures draw the limits over the colored regions, and every scan cell that holds a solution in scope is colored, so that such windows show where they hold solutions. They are sensitive to the details of the limits. The entry of the electron-coupled ALP at $S\leq0.1$ lies in such a window near $20$~MeV, between the limits of Orsay and NA64, and would be lower by about half an e-fold without it. Where a compilation offers alternative versions of a limit, I use the standard one. For the supernova limits from the explosion energy of faint supernovae I use an energy deposition of $0.1\times10^{51}$~erg throughout. On the scan without the finer points, the alternative versions leave every entry of \cref{tab:summary} unchanged. It is the requirement of a thermal mediator that shapes the lower edge in coupling of the regions in scope.

\section{Slope formulas}
\label{app:slopes}

This appendix derives the asymptotic forms \cref{eq:slopeuv,eq:slope} of the slope \cref{eq:W}. Write the seed yield per e-fold as $dY_{\rm seed}/d\ln T=C\,T^{n_s}$ and the growth rate per Hubble time as $\gamma(T)=\gamma_{\rm RH}(T/\TRH)^{n_g}$ above $T_*$.

For ultraviolet growth, $n_g>0$, the exponent accumulated below $T$ is $E(T)=\gamma(T)/n_g$ up to a constant of order $\gamma(T_*)$, which is negligible at large $\TRH$. With $u=E(T)$ as the variable, $d\ln T=du/(n_gu)$ and $T^{n_s}\propto u^{r}$ with $r=n_s/n_g$, so that
\begin{equation}
  \int^{\TRH}W\,d\ln T\propto\frac1{n_g}\int^{E}u^{r-1}e^{u}\,du=\frac{E^{r-1}e^{E}}{n_g}\left[1-\frac{r-1}{E}+O(E^{-2})\right],
\end{equation}
where $E=E(\TRH)$. Dividing $W(\TRH)\propto E^{r}e^{E}$ by this gives $\Sloc=n_gE[1+(r-1)/E+O(E^{-2})]=n_gE+n_s-n_g+O(1/E)$, which is \cref{eq:slopeuv}. Since the integrand is dominated by $u$ within one unit of $E$, the relic density is dominated by the dark pions produced within $1/(n_gE)$ of an e-fold below $\TRH$.

For infrared growth, $n_g<0$, with an infrared seed, $n_s<0$, a dark pion produced at $T>T_*$ receives the growth from below $T$, which differs from the total exponent $E_\infty$ by $u(T)=\int_{\ln T}^{\infty}\gamma\,d\ln T'=\gamma(T)/|n_g|$. Then $E(T)=E_\infty-u$, $d\ln T=-du/(|n_g|u)$, $T^{n_s}\propto u^{r}$ with $r=n_s/n_g>0$, and
\begin{equation}
  \int^{\TRH}W\,d\ln T\propto\frac{e^{E_\infty}}{|n_g|}\int_{u_{\rm RH}}^{\infty}u^{r-1}e^{-u}\,du=\frac{e^{E_\infty}}{|n_g|}\,\Gamma(r,u_{\rm RH}),
\end{equation}
with $u_{\rm RH}=\gamma(\TRH)/|n_g|$, while $W(\TRH)\propto u_{\rm RH}^{r}e^{E_\infty-u_{\rm RH}}$. The ratio is \cref{eq:slope}. For $n_s=n_g=-1$, $r=1$ and $\Gamma(1,u)=e^{-u}$, so $\Sloc=u_{\rm RH}=\gamma(\TRH)\simeq E_\infty T_*/\TRH$, since $E_\infty\simeq\gamma(T_*)$ for a growth that stops at $T_*$.

\bibliographystyle{JHEP}
\bibliography{references}
\end{document}